\documentclass[%
reprint,
superscriptaddress,
nofootinbib,
amsmath,amssymb,
nolongbibliography,
aps,
prb,
floatfix,
]{revtex4-2}

\usepackage{graphicx}
\usepackage{dcolumn}
\usepackage{bm}
\usepackage{url}
\usepackage[colorlinks=true,linkcolor=blue, citecolor=blue, urlcolor=blue,]{hyperref}

\begin{document}

\preprint{APS}

\title{Overcoming the tradeoff between time-resolution and reliability in local structure determination}

\author{Rana Hossain}
\email{rana@eng.hokudai.ac.jp}
\affiliation{%
 Faculty of Engineering, Hokkaido University, Kita 13, Nishi 8, Sapporo 060-8628, Japan
}

\author{Koji Ohara}
\affiliation{%
 Faculty of Materials for Energy, Shimane University, 1060 Nishi-Kawatsu-cho, Matsue, Shimane 690-8504, Japan
}

\author{Koki Muraoka}
\affiliation{%
 Department of Chemical System Engineering, The University of Tokyo, 7-3-1 Hongo, Bunkyo-ku, Tokyo 113-8656, Japan
}

\author{Satoshi Hiroi}
\affiliation{%
 Faculty of Materials for Energy, Shimane University, 1060 Nishi-Kawatsu-cho, Matsue, Shimane 690-8504, Japan
}

\author{Maxence Vigier}
\affiliation{%
 CNRS, University of Orléans, CEMHTI UPR3079, 1d avenue de la Recherche Scientifique, 45071 Orléans, France
}

\author{Michael J. Pitcher}
\affiliation{%
 CNRS, University of Orléans, CEMHTI UPR3079, 1d avenue de la Recherche Scientifique, 45071 Orléans, France
}

\author{Akira Miura}
\email{amiura@eng.hokudai.ac.jp}
\affiliation{%
 Faculty of Engineering, Hokkaido University, Kita 13, Nishi 8, Sapporo 060-8628, Japan
}

\date{\today}

\begin{abstract}
The unprecedented time resolution available at modern X-ray sources enables tracking rapid local structural changes through atomic pair distribution function (PDF) analysis.
\
However, measuring rapid PDFs is challenging due to the amplification of both systematic and random errors because the coherent scattering power of atoms decays sharply.
\
Here, a physics-based analytical method is presented that leverages the reciprocal mean-squared atomic scattering factor and a single instrument-dependent scaling parameter to identify and compensate for these residual errors by enforcing the asymptotic limit of the structure factor.
\
This method is validated using standard and high-time-resolution (1--10\,s) total-scattering measurements across multiple synchrotron beamlines and reference materials.
\
The methodology is implemented in an automated, end-to-end PDF analysis framework encompassing data reduction to structure refinement.
\
Application of this framework resolves contradictory local structures of $\mathrm{Y_3Al_5O_{12}}$ (YAG) and $\mathrm{Ag_2S}$.
\
The results indicate local symmetry breaking in YAG attributed to short-range polyhedral distortions arising from antisite $\mathrm{Y}$.
\
Additionally, temperature-dependent PDF analysis of $\mathrm{Ag_2S}$ shows a gradual loss of Ag--Ag and gain in S--S pairwise correlations within the monoclinic local framework, averaging to long-range cubic symmetry at high temperatures.
\
The methodology and framework presented in this study provide a robust foundation for reliable and reproducible PDF analysis, particularly for \textit{in situ} and \textit{operando} experiments where high time resolution is essential.
\end{abstract}

\maketitle

\section{Introduction}
The performance of a material is fundamentally shaped by its local structure~\cite{Egami2003a, Zhu2021}.
\
Local structure generally refers to deviations in local atomic arrangements relative to the average structure, such as short-range order in glasses, disorder in crystals, defects, local lattice distortions, and local symmetry breaking~\cite{Egami2003a, Zhu2021, Petkov2002, Kohara2004, Juhas2006, Sheng2006, Billinge2007, Kohara2014, Keen2015, Kim2015, Lappas2019, Drewitt2026, Griffiths2024}.
\
The study of local structure is grounded in the Debye scattering equation~\cite{Debye1915}, which expresses the scattered intensity as a sum over all pairwise interatomic distances.
\
Therefore, this formalism applies to any material regardless of the degree of atomic order or crystallinity~\cite{Egami2003a, Zhu2021, Petkov2002, Kohara2004, Juhas2006, Sheng2006, Billinge2007, Kohara2014, Keen2015, Kim2015, Lappas2019, Drewitt2026, Griffiths2024}.
\
Experimentally, pair distribution function (PDF, $g(r)$~\cite{Egami2003a}) analysis leverages this principle through total (Bragg and diffuse) scattering measurements.
\
The PDF is obtained via the Fourier transform of the structure factor $S(Q)$ (also known as the structure function~\cite{Egami2003a}), extracted through the reduction of raw total-scattering data~\cite{Warren1936, Kaplow1965, Peterson2003}.
\
This real-space function encodes interatomic distances and provides an atomic-scale descriptor of the underlying structure, spanning short-range correlations to long-range periodicity~\cite{Egami2003a, Zhu2021, Petkov2002, Kohara2004, Juhas2006, Sheng2006, Billinge2007, Kohara2014, Keen2015, Kim2015, Lappas2019, Drewitt2026, Griffiths2024}.
\\
\indent
The high flux available from modern X-ray sources enables rapid acquisition of total scattering data, making time-resolved measurements increasingly accessible~\cite{Peterson2003, Kohara2007, Yamada2022, Kawaguchi2024, Yamada2026, Raimondi2023}.
\
Continued developments at synchrotron and X-ray free-electron laser facilities have advanced the achievable time resolution from the second~\cite{Chupas2003, Chupas2004, Chupas2007, Kohara2007, Yamada2026, Yamada2022, Raimondi2023, Kawaguchi2024, DAngelo2023, Vaughan2020} to the femtosecond resolution~\cite{Kim2015, Sapnik2025}.
\
This capability is phenomenal for studying temperature-, pressure-, and time-dependent structural evolution under \textit{in situ} and \textit{operando} conditions~\cite{Chupas2004, Chapman2005, Kraus2025, Hu2013, Ohara2018, Singh2021, Fletcher2021, Chapman2016, Hao2014, Allan2016, Stratford2017}.
\
Although rapid data acquisition is now achievable, several studies have shown that reducing the measurement time can compromise structural insights~\cite{Terban2022, Gallington2023, Stubkjaer2025, DAngelo2023, Kappel2025}.
\
D'Angelo~\textit{et~al.}~\cite{DAngelo2023} demonstrated that shortening the measurement time can deteriorate $S(Q)$ and the PDF to the extent that reliable structural insights are no longer attainable.
\\
\indent
Collecting high-quality data at high energy and high momentum transfer ($Q$) is fundamentally challenging because the X-ray atomic scattering factor falls sharply with increasing $Q$~\cite{Chupas2003, Skinner2012, Terban2022}.
\
This difficulty is further magnified in rapid measurements, where shorter exposure times reduce counting statistics~\cite{Peterson2003}.
\
Kaplow~\textit{et~al.}~\cite{Kaplow1965} and Peterson~\textit{et~al.}~\cite{Peterson2003} demonstrated that total scattering data, whether obtained from X-ray or neutron sources, carry both random and systematic errors that are often too subtle to be noticed.
\
Random errors introduce statistical noise, whereas systematic errors produce slowly varying, long-wavelength distortions in the structure factor~\cite{Kaplow1965, Peterson2003}.
\
Both manifest as spurious features in the PDF, particularly in the vicinity of short-range correlations~\cite{Peterson2003, Kaplow1965}---which are crucial for understanding local structure.
\
Standard corrections, such as those for double scattering, polarization, absorption, background, and fluorescence~\cite{WAGNER1978}, are therefore insufficient and require additional treatment~\cite{Peterson2003, Kaplow1965}.
\\
\indent
To address these experimental artifacts, various empirical data-correction schemes have been developed by the community~\cite{Terban2022, Petkov1989, Xiangyun2004, Peterson2003, Juhas2006, Gallington2023}.
\
Nonetheless, the literature increasingly shows that data reduction via different schemes often yields non-negligible variations in PDFs, potentially leading to divergent structural conclusions from the same measurement~\cite{Stubkjaer2025, Gallington2023}.
\
An \textit{in situ} study by Stubkjaer~\textit{et~al.}~\cite{Stubkjaer2025} found that structural parameters (including lattice parameters) vary significantly depending on the choice of data-processing and structure-refinement tools.
\
This inconsistency may stem from the fact that these empirical parameters require manual adjustment and do not objectively satisfy the asymptotic limits [Eq.~\eqref{eq:asym_limits}] of $S(Q)$~\cite{Peterson2003}, from which the PDF is derived.
\\
\indent
In this study, it is shown that the residual intensity can be expressed analytically through the atomic scattering factor [Eq.~\eqref{eq:ise_definition}]---the very quantity whose decay makes high-$Q$ data vulnerable~\cite{Chupas2003, Chupas2007, Skinner2012}.
\
The method is validated using several reference materials measured across multiple independent synchrotron beamlines.
\
This method is implemented in \textit{PDF-RABBIT}~\cite{PDFRABBIT}, a freely available, automated framework spanning from the processing of raw intensity to structure refinement.
\
Using \textit{PDF-RABBIT}, the effect of measurement time on $S(Q)$ and the PDF is systematically evaluated.
\
This framework is applied to YAG~\cite{Lupei2016} and superionic $\mathrm{Ag_2S}$~\cite{Brix2025} to resolve their previously contradictory and undetermined local structures, respectively.
\begin{figure}[htb]
    \centering
    \includegraphics[width=0.95\linewidth]{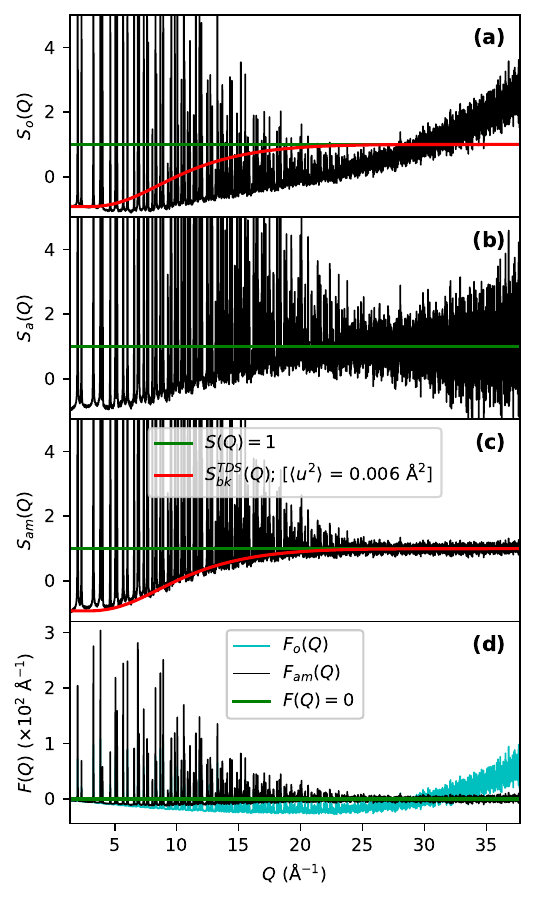}
    \caption{\textbf{Residual error correction for CeO$_2$.}
    (a)~The structure factor, $S_{\mathrm{o}}(Q)$, obtained following standard corrections [as of Eq.\eqref{eq:So}], showing deviation from the ideal behavior.
    (b)~Ideal characteristics restored by additive error correction, except for the amplified noise in the high-$Q$ region.
    (c)~The additive- and multiplicative-error-corrected structure factor, $S_{\mathrm{am}}(Q)$, showing reduced noise compared to that in $S_{\mathrm{a}}(Q)$.
    (d)~Comparison of the experimental reduced structure factor following standard corrections, $F_{\mathrm{o}}(Q)$, and additional residual error correction, $F_{\mathrm{am}}(Q)$.}
    \label{fig:Ise}
\end{figure}
\section{Formulation and Validation}
\subsection{Standard correction}
In an X-ray total-scattering measurement, the scattering intensity is recorded at wavelength $\lambda$ as a function of momentum transfer $Q = 4\pi\sin\theta/\lambda$ at scattering angle $2\theta$.
\
The measured intensity comprises additive and multiplicative contributions from several sources and scattering processes, which must be eliminated to isolate the sample-only contribution ($I_{\mathrm{sam}}$) to the total intensity.
\
The total intensity ($I_{\mathrm{total}}$) is generally written as~\cite{Warren1970, WAGNER1978, Petkov1989, Petkov1993, Juhas2013}
\begin{equation}
\begin{split}
I_{\mathrm{total}} ={}& (1+D_f)\,P_f\,\theta_d\,A_{s,sc}\,I_{\mathrm{sam}} \\
&+ B_s\left[(I_{\mathrm{con}} - I_{\mathrm{air}})\,
   \frac{A_{c,sc}}{A_{s,sc}\,A_{c,c}}
   + \frac{I_{\mathrm{air}}}{A_{s,sc}}\right] \\
   &+ I_{\mathrm{flu}},
\end{split}
\label{eq:Itotal}
\end{equation}
where the multiplicative factors $D_f$, $P_f$, and $\theta_d$ denote the ratio of double-to-single scattered intensity, polarization factor, and oblique-incidence factor, respectively.
\
The absorption factors $A_{s,sc}$, $A_{c,sc}$, and $A_{c,c}$ account for beam attenuation of sample scattering by the sample and container, container scattering by the sample and container, and container scattering by the container alone, respectively~\cite{Paalman1962}.
\
The additive components include container scattering ($I_{\mathrm{con}}$), air scattering ($I_{\mathrm{air}}$), and an intensity offset due to fluorescence ($I_{\mathrm{flu}}$)~\cite{Petkov1989, Xiangyun2004, Soper2011}, with $B_s$ serving as a scaling factor for background intensity.
\
The origins of these additive and multiplicative contributions to $I_{\mathrm{total}}$ are well known, and the theoretical principles for calculating the associated factors are well established~\cite{Egami2003b}.
\
Accordingly, the process of extracting $I_{\mathrm{sam}}$ is commonly referred to as standard data correction~\cite{Peterson2003}.
\
A step-by-step example of standard correction applied to $I_{\mathrm{total}}$ is shown in Supplementary Material~\cite{SupplMater} (SM) Fig.~S1.
\\
\indent
The corrected $I_{\mathrm{sam}}$ remains in a arbitrary unit.
\ 
 Krogh--Moe--Norman (KMN) sum rule~\cite{Krogh-Moe1956, Norman1957} is applied to normalize the intensity to the electronic scale:
\begin{equation}
\begin{aligned}
\mathcal{N}_{\mathrm{o}} &= \left[ -2\pi^{2}\rho_{n} + \int_{Q_{\mathrm{min}}}^{Q_{\mathrm{max}}} \frac{Q^{2}\bigl(I_{\mathrm{incoh}} + \langle f^{2}\rangle \bigr)}{\langle f\rangle^{2}}\,\mathrm{d}Q \right] \\
&\quad \times \left[ \int_{Q_{\mathrm{min}}}^{Q_{\mathrm{max}}} \frac{Q^{2}\,I_{\mathrm{sam}}}{\langle f\rangle^{2}}\,\mathrm{d}Q \right]^{-1},
\end{aligned}
\label{eq:kmn}
\end{equation}
where $\mathcal{N}_{\mathrm{o}}$ is the normalization factor, $\rho_{n}$ is the atomic number density, and $I_{\mathrm{incoh}}$ is the incoherent inelastic intensity.
\ 
Note that, here subscript ``$\mathrm{o}$'' indicates that $\mathcal{N}_{\mathrm{o}}$ is derived through the standard corrections for $I_{\mathrm{sam}}$.
\
The angle brackets denote a composition-averaged atomic scattering factor.
\
Details regarding the calculation of $\langle f \rangle^2$, $\langle f^2 \rangle$, and $I_{\mathrm{incoh}}$ are provided in \hyperref[subsec:xsf]{Appendix~\ref*{sec:theo}}.
\
Once the normalized intensity $I^{\mathrm{o}}_{\mathrm{n}} = \mathcal{N}_{\mathrm{o}} \, I_{\mathrm{sam}}$ is obtained, the structure factor $S_{\mathrm{o}}(Q)$ is given by:
\
\begin{equation}
S_{\mathrm{o}}(Q) = 1+ \frac{I^{\mathrm{o}}_{\mathrm{norm}} - (I_{\mathrm{incoh}} + \langle f^2 \rangle)}{\langle f \rangle^2}.
\label{eq:So}
\end{equation}
\
If no residual error remains, $S_{\mathrm{o}}(Q)$ will satisfy the fundamental characteristics of the Faber--Ziman (FZ) structure factor~\cite{Faber1965, Peterson2021, Peterson2003}:
\
\begin{equation}
\left.
\begin{aligned}
&\int_{Q_{\mathrm{min}}}^{Q_{\mathrm{max}}} Q^{2}\,[S_{\mathrm{FZ}}(Q)-1]\,\mathrm{d}Q = -2\pi^{2}\rho_{n}, \\[1ex]
&\frac{1}{N_p}\sum_{Q=Q_{\mathrm{c}}}^{Q_{\mathrm{max}}} S_{\mathrm{FZ}}(Q) = \langle S_{\mathrm{FZ}}(Q)\rangle = 1, \\[1ex]
&S_{\mathrm{FZ}}(Q_{\mathrm{min}}) = 1 - \frac{\langle f^{2}(Q_{\mathrm{min}})\rangle}{\langle f(Q_{\mathrm{min}})\rangle^{2}},
\end{aligned}
\,\right\}
\label{eq:asym_limits}
\end{equation}
where $[Q_{\mathrm{min}}, Q_{\mathrm{max}}]$ is the measurement range, $[Q_{\mathrm{c}}, Q_{\mathrm{max}}]$ is the high-$Q$ evaluation window, and $N_p$ is the number of data points within the high-$Q$ evaluation window.
\\
\indent
Corrections to the data, however, are never fully complete due to the simplified nature of standard corrections~\cite{Peterson2003, Skinner2012, Kaplow1965}, resulting in a structure factor that often deviates from the asymptotic limits $S_{\mathrm{FZ}}(Q)$ (see Fig.~\ref{fig:Ise}a).
\
Nevertheless, the effect of residual errors that leaved by standard corrections can be readily quantified from the high-$Q$ misfit between $I^{\mathrm{o}}_{\mathrm{n}}$ and the baseline, $\langle f^{2} \rangle + I_{\mathrm{incoh}}$ for normalization (see SM Figs.~S1 and S2).
\begin{figure}[htb]
\centering
\includegraphics[width=0.95\linewidth]{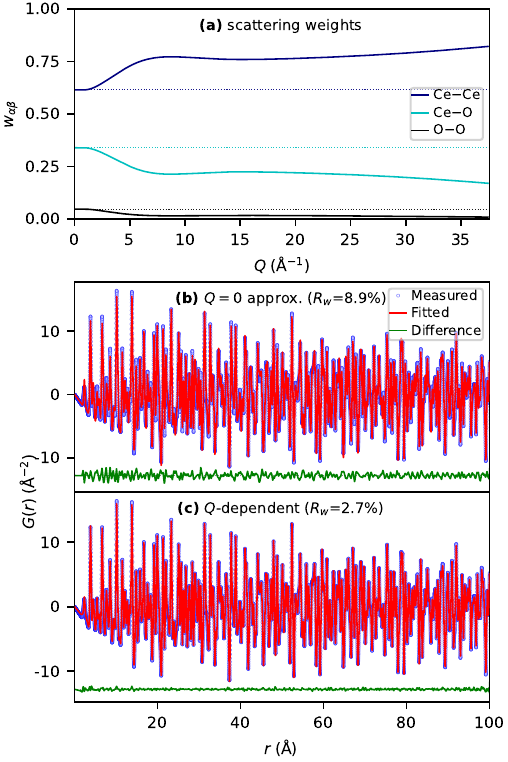}
\caption{\textbf{$Q$ dependence of the calculated PDF.}
(a)~Faber--Ziman scattering weights $w_{\alpha\beta}(Q)$ for $\mathrm{CeO_2}$ over the measured $Q$ range.
Solid lines represent the $Q$-dependent weights from Eq.~\eqref{eq:wQ}, whereas dotted lines represent the weights evaluated with WKM approximation.
Refinements of the measured $G(\mathrm{r})$ for $\mathrm{CeO_2}$ using (b)~the $Q = 0\,\text{\AA}^{-1}$ and (c)~the $Q$-dependent weights.}
\label{fig:CeO2_Q_dependence}
\end{figure}
\subsection{Correction to residual error}
Let us extend the KMN method [as in Eq.~\eqref{eq:kmn}] to implicitly incorporate the $Q$-dependent residual error intensity, $I_{\epsilon}$, as follows:
\
\begin{equation}
\begin{aligned}
\mathcal{N}_{\mathrm{a}} &= \left[ -2\pi^{2}\rho_{n} + \int_{Q_{\mathrm{min}}}^{Q_{\mathrm{max}}} \frac{Q^{2}\bigl(I_{\mathrm{incoh}} + I_{\epsilon} + \langle f^{2}\rangle \bigr)}{\langle f\rangle^{2}}\,\mathrm{d}Q \right] \\
&\quad \times \left[ \int_{Q_{\mathrm{min}}}^{Q_{\mathrm{max}}} \frac{Q^{2}\,I_{\mathrm{sam}}}{\langle f\rangle^{2}}\,\mathrm{d}Q \right]^{-1}.
\end{aligned}
\label{eq:modified_kmn}
\end{equation}
Note that if $I_{\epsilon} \neq 0$, the normalization factors $\mathcal{N}_{\mathrm{o}} \neq \mathcal{N}_{\mathrm{a}}$, and hence $I^{a}_{\mathrm{n}} = \mathcal{N}_{\mathrm{a}} \, I_{\mathrm{sam}} \neq I^{\mathrm{o}}_{\mathrm{n}}$.
\
The quantity $I_{\epsilon}$ can be expressed in terms of $\langle f \rangle^{2}$ as:
\
\begin{equation}
I_{\epsilon} = \eta\,\langle f(Q_{\mathrm{min}})\rangle^{2} \left[\frac{1}{\langle f(Q_{\mathrm{max}})\rangle^{2}} - \frac{1}{\langle f(Q_{\mathrm{max}} - Q)\rangle^{2}}\right],
\label{eq:ise_definition}
\end{equation}
where $\eta$ is a instrument and/measurement-dependent scaling factor for a given sample.
\
The value of $\eta$ is determined during normalization by matching the high-$Q$ region to the reference baseline, $\langle f^{2} \rangle + I_{\mathrm{incoh}} + I_{\epsilon}$ (see SM Fig.~S2), in accordance with Eq.~\eqref{eq:modified_kmn}.
\\
\indent
The presence of $I_{\epsilon}$ have both additive and multiplicative effects on the measured intensity.
\
The additive-corrected structure factor, $S_{\mathrm{a}}(Q)$, is given by:
\
\begin{equation}
\begin{aligned}
S_{\mathrm{a}}(Q) &= 1+ \frac{I^{\mathrm{a}}_{\mathrm{norm}} - (I_{\mathrm{incoh}} + I_{\epsilon} + \langle f^2 \rangle)}{\langle f \rangle^2} \\
&= S_{\epsilon}(Q) - a(Q),
\end{aligned}
\label{eq:Sa}
\end{equation}
where $a(Q) = I_{\epsilon}/\langle f\rangle^{2}$ is the additive error in $S_{\epsilon}(Q)$.
\
Because the weighting factor $\langle f\rangle^{2}$ decreases sharply, $a(Q)$ becomes increasingly amplifie (see SM Fig.~S2).
While the additive correction resolves the $Q$-dependent systematic long-wavelength distortion, the associated random noise remains amplified  (see Fig.~\ref{fig:Ise}b).
\
In experimental measurements, this random noise can become too severe to resolve a meaningful PDF.
\ 
This is because high-$Q$ noise is also amplified by the factor $1/\langle f \rangle^{2}$ in $S_{\mathrm{a}}(Q)$.
\
The amplification of random noise can also be suppressed via multiplicative error factor $m(Q)$ constructed from $a(Q)$ as follows:
\
\begin{equation}
\begin{aligned}
S_{\mathrm{am}}(Q) - 1 &= \frac{1}{1+a(Q)}\,\big[\,S_{\mathrm{a}}(Q) - 1\,\big] \\
&= m(Q)\,\big[\,S_{\mathrm{a}}(Q) - 1\,\big],
\end{aligned}
\label{eq:S_am}
\end{equation}
where $S_{\mathrm{am}}(Q)$ is the additive- and multiplicative-error-corrected structure factor (see Fig.~\ref{fig:Ise}c).
\
The multiplicative factor, $m(Q) \rightarrow 1$ as $a(Q) \rightarrow 0$ and $m(Q) \rightarrow 0$ as $a(Q) \rightarrow \infty$.
\ 
The reduced structure factor follows:
\begin{equation}
F_{\mathrm{am}}(Q) = Q[S_{\mathrm{am}}(Q) -1].
\label{eq:fam}
\end{equation}
Note that both additive and multiplicative corrections are anchored to the same underlying quantity, $\eta$, as defined in Eq.~\eqref{eq:ise_definition}.
\
In cases where no correction for $I_{\epsilon}$ is required (i.e., $\eta = 0$), Eq.~\eqref{eq:modified_kmn} formally reduces to the conventional KMN normalization given in Eq.~\eqref{eq:kmn}.
\subsection{X-ray PDF from structure}
\
In total-scattering analysis, the experimentally observed reduced PDF, $G_{\mathrm{obs}}(r)$, is obtained from the observed reduced structure factor, $F_{\mathrm{obs}}(Q)$, via a sine Fourier transform:
\begin{equation}
G_{\mathrm{obs}}(r)=\frac{2}{\pi}\int_{Q_{\mathrm{min}}}^{Q_{\mathrm{max}}}\!
F_{\mathrm{obs}}(Q)\sin(Qr)\,\mathrm{d}Q.
\label{eq:Gexp}
\end{equation}
In structural modeling, $G_{\mathrm{obs}}(r)$ is reproduced for a trial structure by summing over all pairwise interatomic distances~\cite{Farrow2007, Juhas2015, Neder2020, Coelho2015}
\begin{equation}
\begin{aligned}
G_{\mathrm{calc}}(r) = &\frac{1}{Nr}\sum_{i}\sum_{j\neq i}
\frac{f_i(Q)\,f_j(Q)}{\langle f(Q)\rangle^{2}}\,
\delta(r-r_{ij}) \\
&- 4\pi r\rho_n,
\end{aligned}
\label{eq:gcalc}
\end{equation}
where $N$ is the number of atoms in the model, $\rho_n$ is the atomic number density, and $r_{ij}$ is the distance between atoms $i$ and $j$ ($r_{ij} > 0$).
\ 
Details on $\delta(r-r_{ij})$ and $G_{\mathrm{calc}}(r)$ is given in \hyperref[sec:smbr]{Appendix~\ref*{sec:smbr}}.
\
In small-box refinement~\cite{Farrow2007, Juhas2015, Neder2020, Coelho2015}, atomic form factors are often evaluated at a fixed momentum transfer, typically $Q = 0\,\text{\AA}^{-1}$, following the Warren--Krutter--Morningstar (WKM) approximation~\cite{Warren1936}.
\
This simplification rests on the assumption that the ratio $f_i(Q)f_j(Q)/\langle f(Q)\rangle^2$ remains constant across $Q$.
\
While valid for neutron scattering because nuclear scattering lengths are $Q$-independent, this assumption does not hold for X-ray PDF analysis due to the $Q$ dependence of atomic form factors, particularly when the ratio varies significantly over the measured $Q$ range (see Fig.~\ref{fig:CeO2_Q_dependence}a)~\cite{Neder2020}.

\
For a given structure, the PDF can also be calculated using $Q$-dependent atomic form factors via the Faber--Ziman decomposition~\cite{Faber1965, Svab1994} by constructing the partial pair distribution functions
\begin{equation}
g_{\alpha\beta}(r)=\frac{\frac{1}{N}\sum_{i\in\alpha}\sum_{j\in\beta}\delta(r-r_{ij})}
{4\pi r^{2}\,(2-\delta_{\alpha\beta})\,c_\alpha\,\rho_\beta} ,
\label{eq:gab}
\end{equation}
where $\alpha$ and $\beta$ denote atomic species in the pair, $\rho_\beta = c_\beta\rho_0$ is the partial number density of species $\beta$, $c_\alpha$ is the atomic fraction of species $\alpha$, $\delta_{\alpha\beta}$ is the Kronecker delta, and $N$ is the total number of atoms.
\
Accordingly, the partial reduced structure factor is obtained via the sine Fourier transform
\begin{equation}
F_{\alpha\beta}(Q)=4\pi\rho_0\!\int_0^{\infty}\!
r\,[g_{\alpha\beta}(r)-1]\sin(Qr)\,\mathrm{d}r ,
\label{eq:Fab}
\end{equation}
and the total calculated reduced structure factor is expressed as their weighted sum
\begin{equation}
F_{\mathrm{calc}}(Q)=\sum_{\alpha\le\beta} w_{\alpha\beta}(Q)\,F_{\alpha\beta}(Q) ,
\label{eq:Fsum}
\end{equation}
with the $Q$-dependent Faber--Ziman weights defined as
\begin{equation}
w_{\alpha\beta}(Q) = (2-\delta_{\alpha\beta})\,c_\alpha c_\beta\,
\frac{f_\alpha(Q)\,f_\beta(Q)}{\langle f(Q)\rangle^{2}} ,
\label{eq:wQ}
\end{equation}
where $\sum_{\alpha\le\beta} w_{\alpha\beta}(Q) = 1$.
\\
\indent
Figures~\ref{fig:CeO2_Q_dependence}(b) and~\ref{fig:CeO2_Q_dependence}(c) compare the two approaches for calculating $G(r)$ from the $\mathrm{CeO_2}$ structure.
\
Using the same measured $G(r)$ and starting structure, the $Q$-dependent refinement achieves greater accuracy than the WKM approximation, substantially flattening the difference curve.
\
Furthermore, $Q$-dependent PDF modeling provides a more physically realistic atomic displacement parameter for the oxygen atom ($U_{\mathrm{iso}} \sim 0.007\,\text{\AA}^2$) compared to the $\sim 0.020\,\text{\AA}^2$.
\
This overestimated value agrees with previous reports~\cite{Neder2020, Sapnik2025} that employed the WKM approximation.
\begin{figure*}[htb]
    \centering
    \includegraphics[width=\linewidth]{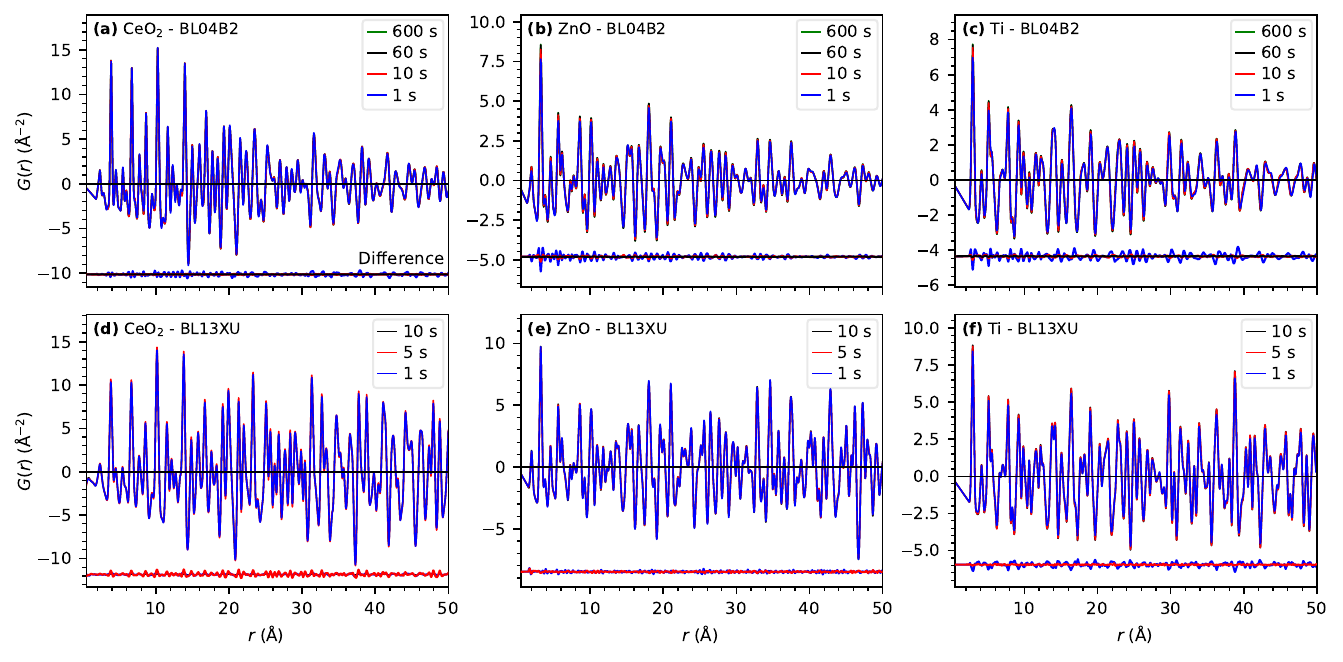}
    \caption{\textbf{Measurement-time dependence of the PDF.}
    (a--c)~Top row: $G(r)$ profiles of $\mathrm{CeO_2}$, $\mathrm{ZnO}$, and $\mathrm{Ti}$ collected at BL04B2 with measurement times of 600, 60, 10, and 1\,s.
    (d--f)~Bottom row: $G(r)$ profiles of the corresponding samples collected at BL13XU with measurement times of 10, 5, and 1\,s.
    Reduced $G(r)$ profiles measured at varying acquisition times are overlaid within each panel.
    Difference curves calculated relative to the longest measurement time (600\,s for BL04B2 and 10\,s for BL13XU) are shown beneath each set of profiles.}
    \label{fig:time}
\end{figure*}
\begin{figure*}[htb]
    \centering
    \includegraphics[width=\linewidth]{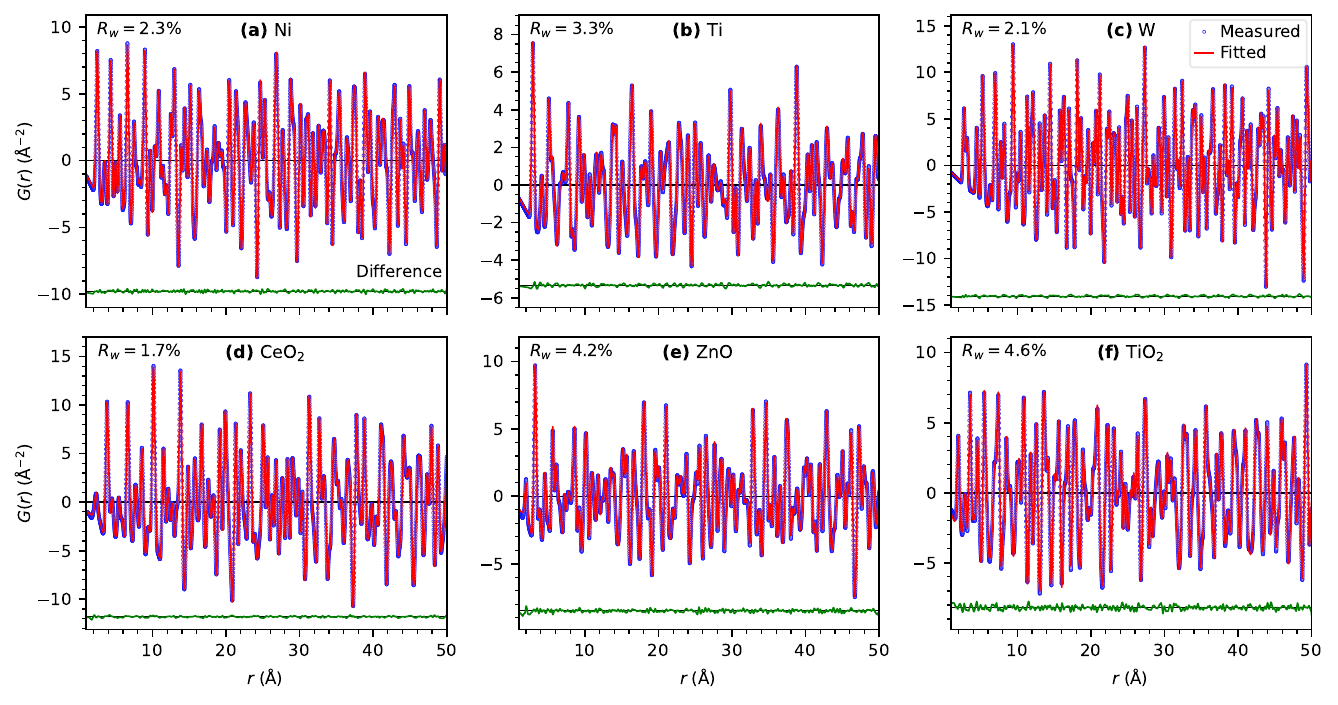}
    \caption{\textbf{Small-box refinement of PDFs obtained with a 1\,s measurement time.}
    Total-scattering measurements were performed at BL13XU for six samples: (a)~FCC $\mathrm{Ni}$, (b)~HCP $\mathrm{Ti}$, (c)~BCC $\mathrm{W}$, (d)~fluorite-type $\mathrm{CeO_2}$, (e)~wurtzite-type $\mathrm{ZnO}$, and (f)~$\mathrm{TiO_2}$.
    Refinements were carried out using PDF-RABBIT.
    For $\mathrm{TiO_2}$, the data were refined as a two-phase mixture of rutile and anatase.}
    \label{fig:fit}
\end{figure*}
\subsection{Transferability}
\
To evaluate the generality of the proposed residual intensity correction method, total-scattering data collected from five synchrotron beamlines---BL13XU~\cite{Kawaguchi2024} (SPring-8), BL04B2~\cite{Yamada2026} (SPring-8), BL08W~\cite{Ohara2018} (SPring-8), ID31~\cite{omd_5f537s6_v1, omd_tjjnhkr_v1} (ESRF), and 6ID-D~\cite{Juhas2013, diffpy_pdfgetx3_examples} (APS)---are analyzed.
\
Measurement details are provided in \hyperref[sec:exp]{Appendix~\ref*{sec:exp}}.
\
SM Fig.~S3 compares the reduced structure factors for $\mathrm{CeO_2}$ and $\mathrm{ZnO}$ obtained with and without the proposed correction (i.e., following standard corrections only).
\
Applying the $I_{\epsilon}$ correction restores the asymptotic behavior of $F(Q)$ while suppressing random noise.
\
As discussed above, the required scaling factor $\eta$ varies for a given composition across these datasets because each beamline operates with a distinct wavelength, sample--detector geometry, $Q$ range, and $Q$ resolution~\cite{Kawaguchi2024, Yamada2026, Ohara2018, Mirolo02026}.
\
Although $m(Q)$ suppresses random noise, the extent of this reduction is constrained by objective functions [see Eq.~\eqref{eq:loss_total} in \hyperref[subsec:auto_ie]{Appendix~\ref{sec:theo}}] that are coupled to the asymptotic limits of $S(Q)$ and $F(Q)$ [Eq.~\eqref{eq:asym_limits}].
\
Therefore, noise suppression cannot take precedence over physical asymptotic limits.
\
The degree of high-$Q$ noise depends on the measurement duration.
\
Measurement-time-dependent noise is compared in SM Fig.~S4 for $\mathrm{CeO_2}$, $\mathrm{ZnO}$, and $\mathrm{Ti}$ collected at BL04B2 and BL13XU.
\
Additional data for $\mathrm{Ni}$, $\mathrm{W}$, and $\mathrm{TiO_2}$ measured at BL13XU are shown in SM Fig.~S5.
\
While longer acquisition times produce lower noise at high $Q$, the proposed correction scheme provides an improved $F(Q)$, particularly for short-time measurements.
\begin{table*}[tbp]
\centering
\caption{\textbf{Refined structural and peak-shape parameters from small-box PDF refinements of the $1\,\text{s}$ datasets.} Estimated standard deviations are given in parentheses. $B_{\mathrm{eq}}$ denotes the equivalent isotropic atomic displacement parameter, defined as $B_{\mathrm{eq}} = 8\pi^{2}U_{\mathrm{eq}}$ with $U_{\mathrm{eq}} = \tfrac{1}{3}\,\mathrm{Tr}(\mathbf{U}_{\mathrm{cart}})$. For the oxides, the two entries correspond to the cation and O atoms, respectively. For $\mathrm{TiO_2}$, the listed values correspond to the major rutile phase.}
\label{tab:refined}
\begin{tabular}{llcccccc}
\hline
Parameter & Method & Ni & Ti & W & CeO$_{2}$ & ZnO & TiO$_{2}$ \\
\hline
\hline
$a$ (\AA) & PDF & 3.5252 & 2.9511 & 3.1655 & 5.4115 & 3.2498 & 4.5936 \\
 & Rietveld & 3.5240 & 2.9507 & 3.1652 & 5.4111 & 3.2496 & 4.5934 \\
\hline
$c$ (\AA) & PDF & --- & 4.6854 & --- & --- & 5.2072 & 2.9590 \\
 & Rietveld & --- & 4.6849 & --- & --- & 5.2062 & 2.9585 \\
\hline
$B_{\mathrm{eq}}$ (\AA$^2$) & PDF & 0.6875 & 0.7401 & 0.3438 & 0.6715/0.7976 & 0.4417/0.6438 & 0.4137/0.3913 \\
 & Rietveld & 0.466 & 0.539 & 0.1668 & 0.254/0.482 & 0.323/0.740 & 0.390/0.271 \\
\hline
\hline
Scale & & 0.9198(7) & 0.9326(9) & 0.9410(6) & 0.9022(5) & 0.9025(12) & 1.235(2) \\
$Q_{\mathrm{damp}}$ (\AA$^{-1}$) & & 0.0075(1) & 0.0091(1) & 0.0068(1) & 0.0108 & 0.0074(2) & 0.0072(2) \\
$Q_{\mathrm{broad}}$ (\AA$^{-1}$) & & 0.0057 & 0.0093 & 0.0053(3) & 0.0001 & 0.0001 & 0.0001 \\
$\delta_1$ (\AA) & & 0.7389 & 1.0744 & 0.89(9) & 1.0458 & 1.98(16) & 0.9(2) \\
$\delta_2$ (\AA$^2$) & & 0 & 0.6214 & 0 & 0 & 0 & 0.5904 \\
\hline
$R_{w}$ (\%) & & 2.3 & 3.3 & 2.1 & 1.7 & 4.2 & 4.6 \\
\hline
\hline
\end{tabular}
\end{table*}
\\
\indent
To assess the effect of this correction in real space, Fig.~\ref{fig:time} compares the measurement-time-dependent $G(r)$ profiles together with difference curves calculated relative to the longest acquisition time.
\
All $G(r)$ profiles are obtained following the residual intensity correction.
\
The resulting difference profiles appear structureless, reflecting the remaining high-$Q$ noise in $F(Q)$ (SM Fig.~S5) rather than structural variations.
\
Despite this residual noise, the $G(r)$ profiles remain consistent down to the shortest measurement time of $1\,\text{s}$ when applying the proposed $I_{\epsilon}$ correction.
\\
\indent
To verify structural fidelity at short measurement times, small-box refinements were performed on the $1\,\text{s}$ PDFs of all six samples measured at BL13XU.
\
These materials encompass distinct bonding types and crystal symmetries: face-centered cubic $\mathrm{Ni}$, hexagonal close-packed $\mathrm{Ti}$, body-centered cubic $\mathrm{W}$, fluorite-type $\mathrm{CeO_2}$, wurtzite-type $\mathrm{ZnO}$, and $\mathrm{TiO_2}$ (modeled as a two-phase rutile--anatase mixture).
\
Figure~\ref{fig:fit} shows the refinement results, with corresponding structural and profile parameters summarized in Table~\ref{tab:refined}.
\
While the lattice parameters for these crystalline materials closely match those determined from Rietveld refinement, the atomic displacement parameters ($B_{\text{eq}}$) exhibit slight variations.
\
Despite these variations, the refined value of $0.74\,\text{\AA}^2$ for $\mathrm{CeO_2}$ agrees better with expected physical values than reported literature values ($1.552\,\text{\AA}^2$~\cite{Neder2020} and $1.58\,\text{\AA}^2$~\cite{Sapnik2025}).
\
The $\mathrm{CeO_2}$ lattice parameters reported from small-box modeling in those studies were $5.4123\,\text{\AA}$~\cite{Neder2020} and $5.4078\,\text{\AA}$~\cite{Sapnik2025}, whereas the value of $5.4115\,\text{\AA}$ obtained with the proposed approach aligns more closely with standard reference values.
\
Furthermore, multiphase refinement of $\mathrm{TiO_2}$ (Fig.~\ref{fig:fit}f) gives $\sim 96\%$ rutile and $\sim 4\%$ anatase, consistent with the phase fractions obtained from Rietveld refinement (see SM Fig.~S6).

\begin{figure*}[tbp]
    \centering
    \includegraphics[width=\linewidth]{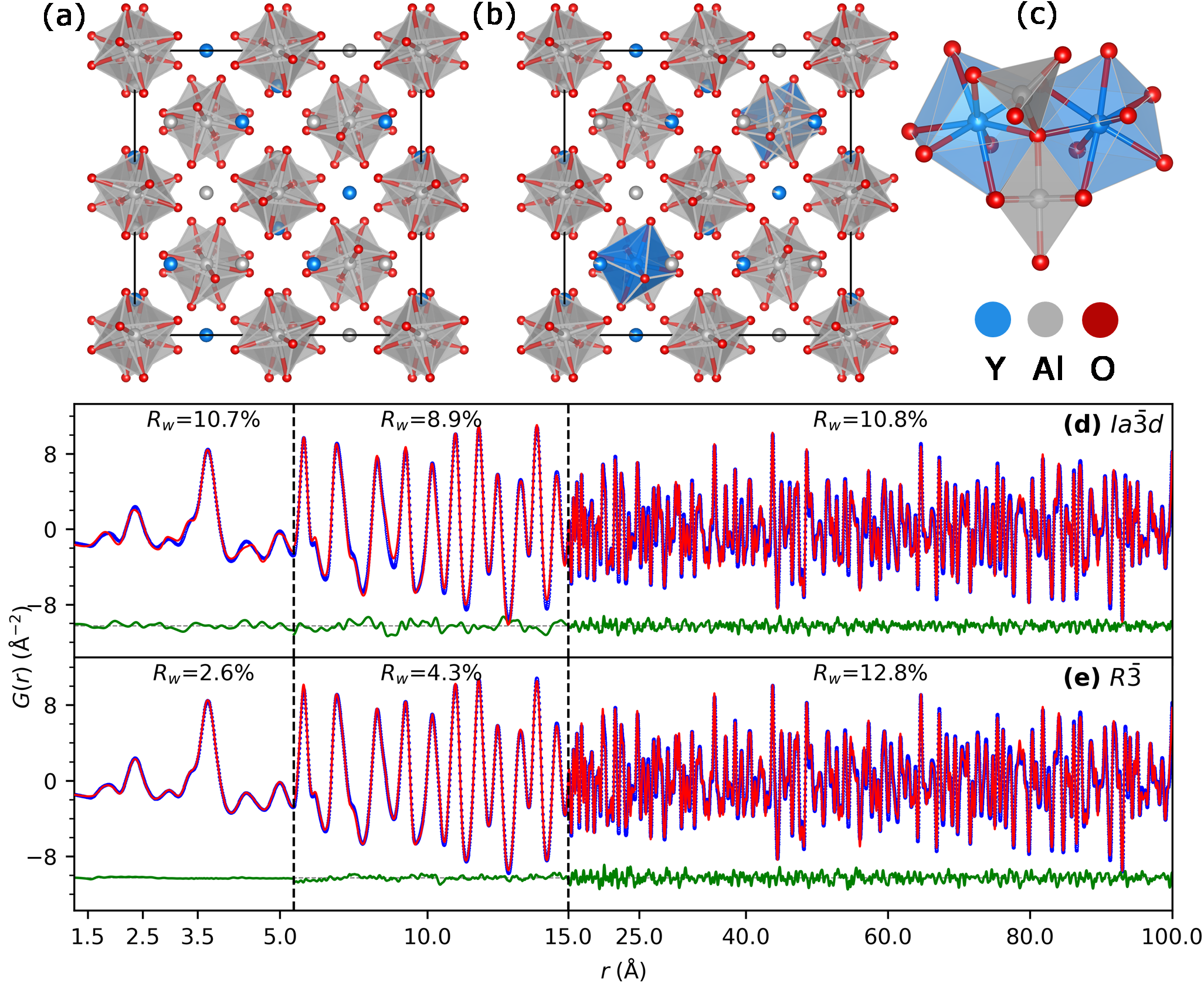}
    \caption{\textbf{Local structure analysis of YAG.}
    (a)~High-symmetry cubic ($Ia\bar{3}d$) and (b)~low-symmetry trigonal ($R\bar{3}$) structures, generated by substituting two octahedral $\mathrm{Al}$ sites with $\mathrm{Y}$ ($\mathrm{AlO_4}$ tetrahedra and $\mathrm{YO_8}$ dodecahedra are omitted for clarity).
    (c)~Interconnected corner-sharing $\mathrm{AlO_4}$/$\mathrm{AlO_6}$ and edge-sharing $\mathrm{YO_8}$ polyhedra.
    (d, e)~Small-box PDF refinements using the (d)~cubic and (e)~trigonal models across the short-range ($1.25$--$5\,\text{\AA}$, left), medium-range ($5$--$15\,\text{\AA}$, middle), and long-range ($15$--$100\,\text{\AA}$, right) regions.
    Trigonal symmetry improves the short- and medium-range agreement, whereas cubic symmetry better describes the average long-range structure.}
    \label{fig:yag}
\end{figure*}
\begin{figure}[tbp]
    \centering
    \includegraphics[width=\linewidth]{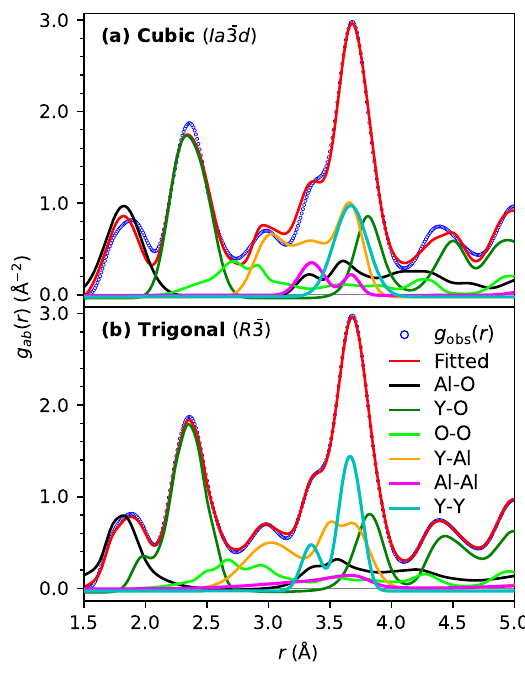}
    \caption{\textbf{Refined pairwise PDFs, $g_{ab}(r)$, of cubic and trigonal YAG.}
    Decomposed atom-pair contributions for the (a)~cubic and (b)~trigonal structures.
    Trigonal distortion resolves the short-range correlations that are poorly reproduced by the cubic model.}
    \label{fig:yag_partials}
\end{figure}
\begin{figure*}[tbp]
    \centering
    \includegraphics[width=0.99\linewidth]{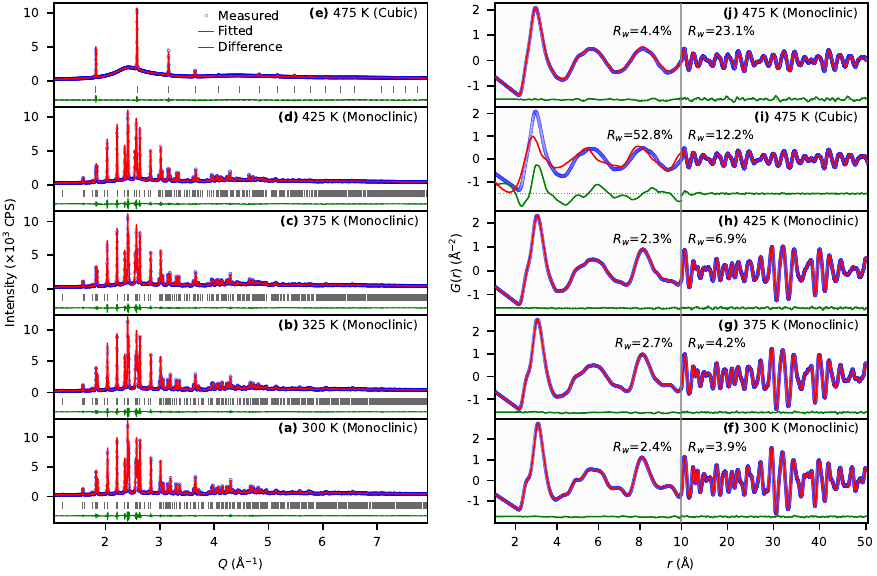}
    \caption{\textbf{Temperature-dependent phase transition of $\mathrm{Ag_2S}$.}
    (a)~Left panel: Reciprocal-space Rietveld refinement profiles of total scattering data collected from $300$ to $475\,\mathrm{K}$.
    Vertical tick marks indicate Bragg reflection positions.
    (b)~Right panel: Real-space fit to the reduced PDF $G(r)$.
    A vertical dotted line at $r = 10\,\text{\AA}$ marks the boundary between short-range ($r \le 10\,\text{\AA}$) and long-range ($r > 10\,\text{\AA}$) refinement regions.}
    \label{fig:Ag2Sc}
\end{figure*}
\begin{figure*}[tbp]
    \centering
    \includegraphics[width=0.99\linewidth]{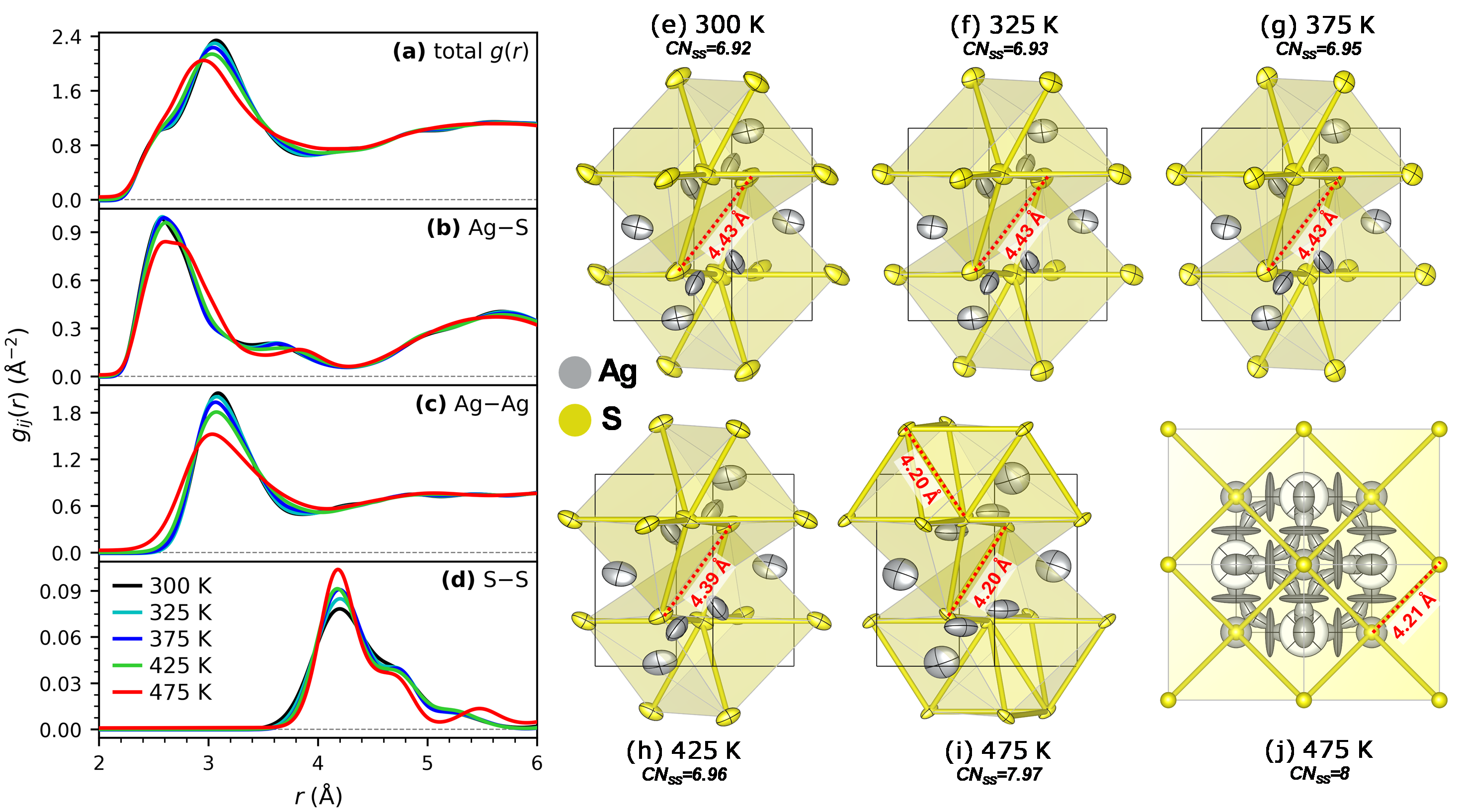}
    \caption{\textbf{Temperature-dependent partial PDFs and refined local structures.}
    \
    Red dotted lines indicate $\mathrm{S\text{--}S}$ interatomic distances within the unit cell.
    \
    (a--d)~Calculated total $g(r)$ and partial $g_{ij}(r)$ PDFs, showing (a)~total $g(r)$, (b)~$\mathrm{Ag\text{--}S}$, (c)~$\mathrm{Ag\text{--}Ag}$, and (d)~$\mathrm{S\text{--}S}$ correlations.
    \
    (e--j)~Structures obtained from short-range refinements in monoclinic symmetry at (e)~$300\,\mathrm{K}$, (f)~$325\,\mathrm{K}$, (g)~$375\,\mathrm{K}$, (h)~$425\,\mathrm{K}$, and (i)~$475\,\mathrm{K}$, and (j)~from a long-range refinement in the cubic phase at $475\,\mathrm{K}$.
    \
    Panel~(j) illustrates the delocalization of $\mathrm{Ag}$ atoms across partially occupied interstitial sites at $475\,\mathrm{K}$.}
    \label{fig:Ag2sp}
\end{figure*}
\section{Application}
\subsection{Local symmetry breaking in YAG}
YAG serves as a standard host matrix for optoelectronic applications and adopts a cubic (space group: $Ia\bar{3}d$) structure first reported by Menzer in 1929~\cite{Menzer1929}.
\
Although the cubic structure is widely recognized, whether the pristine structure strictly adheres to ideal cubic symmetry remains debated in the literature~\cite{Lupei2016}.
\
Subsequent studies following Menzer's initial report proposed two structural models to explain anomalies in single-crystal diffraction and emission spectra: Chenavas~\textit{et~al.}~\cite{Chenavas1978} and Dong and Lu~\cite{Dong1991} advocated a global reduction in crystal symmetry to a trigonal ($R\bar{3}$) structure, whereas Voron'ko~\textit{et~al.}~\cite{voronko1975a, voronko1975b} and Lupei~\textit{et~al.}~\cite{Lupei1995, Lupei1997} attributed the anomalies to local polyhedral distortions.
\
Chenavas~\textit{et~al.}~\cite{Chenavas1978} and Dong and Lu~\cite{Dong1991} proposed an $R\bar{3}$ structure based on the observation of $\{222\}$ diffraction peaks, which are forbidden under cubic symmetry.
\
Dong and Lu~\cite{Dong1991} attributed these reflections to Y atoms substituting at two octahedral Al sites along the $[111]$ direction in $Ia\bar{3}d$ with small atomic displacements.
\
In later work, Lupei~\textit{et~al.}~\cite{Lupei1995, Lupei1997} excluded global symmetry lowering and proposed that forbidden $\{222\}$ reflections---which appear in melt-grown crystals but are absent in flux-grown crystals---originate from random Y occupation at the octahedral Al sites.
\
In a more recent single-crystal X-ray diffraction study, Dobrzycki~\textit{et~al.}~\cite{Dobrzycki2004} found that the lattice parameters deviate slightly from a cubic lattice.
\
Resolving this discrepancy would require determining whether the structural distortion is local~\cite{voronko1975a, voronko1975b, Lupei1995, Lupei1997, Dobrzycki2004} or global~\cite{Chenavas1978, Dong1991} in nature.
\
For this purpose, PDF analysis offers a more direct approach by probing both short- and long-range atomic correlations.
\\
\indent
For small-box refinement, two models are considered (Fig.~\ref{fig:yag}): (i)~an ideal cubic structure and (ii)~a trigonal structure incorporating antisite $\mathrm{Y}$ at the octahedral $\mathrm{Al}$ sites.
\
In the cubic ($Ia\bar{3}d$) structure, $\mathrm{Al}$ occupies the octahedral $16a$ and tetrahedral $24d$ Wyckoff sites, $\mathrm{Y}$ occupies the dodecahedral $24c$ sites, and $\mathrm{O}$ occupies the general $96h$ positions.
\
Ordering $\mathrm{Y}$ antisite defects within the unit cell lowers the $Ia\bar{3}d$ symmetry because all sixteen octahedral $\mathrm{Al}$ ($16a$) sites are crystallographically equivalent.
\
In the trigonal $R\bar{3}$ space group, the octahedral $\mathrm{Al}$ site splits into distinct $3a$, $3b$, $9d$, and $9e$ Wyckoff positions~\cite{Chenavas1978, Dong1991}.
\
Following Dong and Lu~\cite{Dong1991}, two antisite $\mathrm{Y}$ atoms are substituted along the cubic $[111]$ direction (Fig.~\ref{fig:yag}b).
\\
\indent
Figure~\ref{fig:yag}d shows the small-box PDF refinements for the ideal cubic structure ($Ia\bar{3}d$).
\
Over the long-range region, the cubic structure provides better agreement than the trigonal one.
\
The long-range cubic PDF refinement yields lattice parameters and polyhedral bonds that closely align with the Rietveld-refined structure.
\
In the short- to medium-range region, however, the cubic structure exhibits substantial discrepancies, failing to reproduce the local correlations.
\
Short-range refinements indicate a decrease of the octahedral $\mathrm{Al\text{--}O}$ bonds and an increase of the tetrahedral $\mathrm{Al\text{--}O}$ bonds.
\
Similar trends are observed for the $\mathrm{Y\text{--}O}$ bonds.
\
These discrepancies stem from the strict symmetry constraints imposed by the cubic structure, which confines all oxygen atoms to a single $96h$ site.
\
Lowering the symmetry to $R\bar{3}$ via antisite $\mathrm{Y}$ substitution substantially improves the agreement across the short- and medium-range regions (Fig.~\ref{fig:yag}e).
\
This improved fit is attributed to splitting the single $96h$ oxygen site into eight independent $18f$ sites.
\
Additionally, placing the dodecahedral $\mathrm{Y}$ and tetrahedral $\mathrm{Al}$ cations onto general $18f$ positions provides the required positional degrees of freedom to capture the local distortions.
\\
\indent
The origin of the local polyhedral distortions is more clearly understood from the pairwise atomic correlation functions, $g_{ab}(r)$, as shown in Fig.~\ref{fig:yag_partials}.
\
In the cubic structure, the first coordination shell below $2.0\,\text{\AA}$ is expected to be covered by the $\mathrm{Al\text{--}O}$ tetrahedral and octahedral correlations based on the average structure.
\
However, the refinement yields a narrow $\mathrm{Al\text{--}O}$ distribution centered around $1.82\,\text{\AA}$ (see Fig.~\ref{fig:yag_partials}a).
\
Moreover, mismatches in intensity and peak position are observed for the $\mathrm{Y\text{--}O}$ bonds around $2.36\,\text{\AA}$, as well as at $4.4$ and $5.0\,\text{\AA}$.
\
Importantly, all metal--metal correlations are severely displaced, stemming from the fixed $\mathrm{Al}$ and $\mathrm{Y}$ atomic positions imposed by the cubic symmetry.
\
As discussed above, the positional degrees of freedom in the $R\bar{3}$ structure capture these local discrepancies, providing better agreement for the local correlations (see Fig.~\ref{fig:yag_partials}b).
\
Specifically, the $\mathrm{Al\text{--}O}$ correlation is now split into two components at $1.73$ and $1.84\,\text{\AA}$, indicating local tetrahedral and octahedral environments, respectively.
\
Therefore, the additional $\mathrm{Y\text{--}O}$ correlation (centered at $1.97\,\text{\AA}$), arising from $\mathrm{Y}$ substituting on the $\mathrm{Al}$ site, is necessary to reproduce the first coordination shell below $2.0\,\text{\AA}$.
\
Furthermore, this substitution is required to fit the consecutive $\mathrm{Y\text{--}O}$ correlations beyond the first $\mathrm{Y\text{--}O}$ coordination peak centered at $2.35\,\text{\AA}$.
\
This antisite substitution also accounts for the redistribution of metal--metal correlations caused by the additional local $\mathrm{Y}$.
\
Based on these observations, it is evident that the long-range average structure of YAG is best described by the cubic $Ia\bar{3}d$ space group.
\
Conversely, the local polyhedral distortions arise from the breaking of local symmetry, which aligns with previous arguments~\cite{voronko1975a, voronko1975b, Lupei1995, Lupei1997} over global symmetry breaking~\cite{Chenavas1978, Dong1991}.
\subsection{Local structure of superionic \texorpdfstring{$\mathrm{Ag_2S}$}{Ag2S}}

$\mathrm{Ag_2S}$ is a prototypical superionic conductor owing to the liquid-like diffusion of $\mathrm{Ag^+}$~\cite{Simonnin2020, Hsing2024} and has motivated numerous concepts for developing solid electrolytes~\cite{Wang2015}.
\
Upon heating to $\sim 450\,\text{K}$, it undergoes a phase transition from the monoclinic $\alpha$ phase ($P2_1/c$) to the disordered cubic $\beta$ phase ($Im\bar{3}m$)~\cite{Brix2025}.
\
A previous study reported that real-space refinement using average crystallographic structures fails to reproduce its local structure, potentially obscuring the structural origin of its high ionic conductivity~\cite{Brix2025}.
\
Brix~\textit{et~al.}~\cite{Brix2025} attributed these short-range PDF discrepancies to substantial static displacive disorder of $\mathrm{Ag^+}$ ions in the $\alpha$ phase and local lattice distortions in the $\beta$ phase.
\
Resolving these short-range discrepancies provides an ideal benchmark for applying the $I_{\epsilon}$ correction to a structurally complex system.
\\
\indent
Figure~\ref{fig:Ag2Sc} presents the temperature-dependent structural evolution of $\mathrm{Ag_2S}$, together with reciprocal- and real-space refinements.
\
The diffraction patterns show that the transition to the cubic phase is complete by $475\,\text{K}$, whereas the temperature-dependent $G(r)$ profiles indicate that structural changes are confined primarily to medium- and long-range correlations ($r > 10\,\text{\AA}$).
\
Small-box PDF refinements were performed with the refinement range partitioned at $10\,\text{\AA}$ into short- and long-range regimes.
\
Below $475\,\text{K}$, the monoclinic model accounts for both regimes.
\
At $475\,\text{K}$, the cubic model accurately reproduces the long-range correlations but fails in the short-range regime [Fig.~\ref{fig:Ag2Sc}(i)].
\
Because the local correlations remain largely unchanged across the transition, an additional refinement was performed using the monoclinic model refined at $425\,\text{K}$.
\
As shown in Fig.~\ref{fig:Ag2Sc}(j), the monoclinic model accurately reproduces the short-range correlations.
\
However, it fails to account for the long-range regime.
\
Consequently, the macroscopic cubic symmetry—characterized by $\mathrm{Ag^+}$ delocalized across partially occupied interstitial sites—arises from spatial averaging over extended length scales, whereas the local structure retains monoclinic order.
\\
\indent
Figure~\ref{fig:Ag2sp} shows the temperature-dependent evolution of the total PDF, $g(r)$, and partial PDFs, $g_{ij}(r)$ (Figs.~\ref{fig:Ag2sp}a--d).
\
In Fig.~\ref{fig:Ag2sp}a, the first shoulder peak in $g(r)$, which arises from the $\mathrm{Ag\text{--}S}$ correlation (Fig.~\ref{fig:Ag2sp}b), broadens with increasing temperature.
\
At $475\,\text{K}$, the first $\mathrm{Ag\text{--}S}$ correlation exhibits a bimodal distribution, evidenced by peak splitting from large displacements of $\mathrm{Ag}$ atoms between the two symmetrically inequivalent $\mathrm{Ag}$ sites in the monoclinic cell.
\
This $\mathrm{Ag}$ displacement also reduces the intensity of the first $\mathrm{Ag\text{--}Ag}$ peak (Fig.~\ref{fig:Ag2sp}c), indicating a loss of $\mathrm{Ag\text{--}Ag}$ coordination.
\
Conversely, the first $\mathrm{S\text{--}S}$ peak sharpens and intensifies at $475\,\text{K}$ (Fig.~\ref{fig:Ag2sp}d) as its high-$r$ shoulder diminishes, indicating higher $\mathrm{S\text{--}S}$ coordination.
\
This coordination enhancement agrees with the refined structures across temperature (Figs.~\ref{fig:Ag2sp}e--j).
\
Within the monoclinic local structure, the $\mathrm{S\text{--}S}$ interatomic distance (red dotted lines) contracts from $4.43\,\text{\AA}$ at $300\text{--}375\,\text{K}$ (Figs.~\ref{fig:Ag2sp}e--g) to $4.39\,\text{\AA}$ at $425\,\text{K}$ (Fig.~\ref{fig:Ag2sp}h), reaching $4.20\,\text{\AA}$ at $475\,\text{K}$ (Fig.~\ref{fig:Ag2sp}i), comparable to the $4.21\,\text{\AA}$ separation in the cubic phase (Fig.~\ref{fig:Ag2sp}j).
\
Consequently, the effective $\mathrm{S\text{--}S}$ coordination number ($\mathrm{CN}_{\mathrm{SS}}$) increases from $6.92$ at $300\,\text{K}$ to $7.97$ at $475\,\text{K}$, approaching the ideal value of $8$ for a bcc S sublattice (Fig.~\ref{fig:Ag2sp}j).
\begin{figure*}[!htb]
    \centering
    \includegraphics[width=0.99\linewidth]{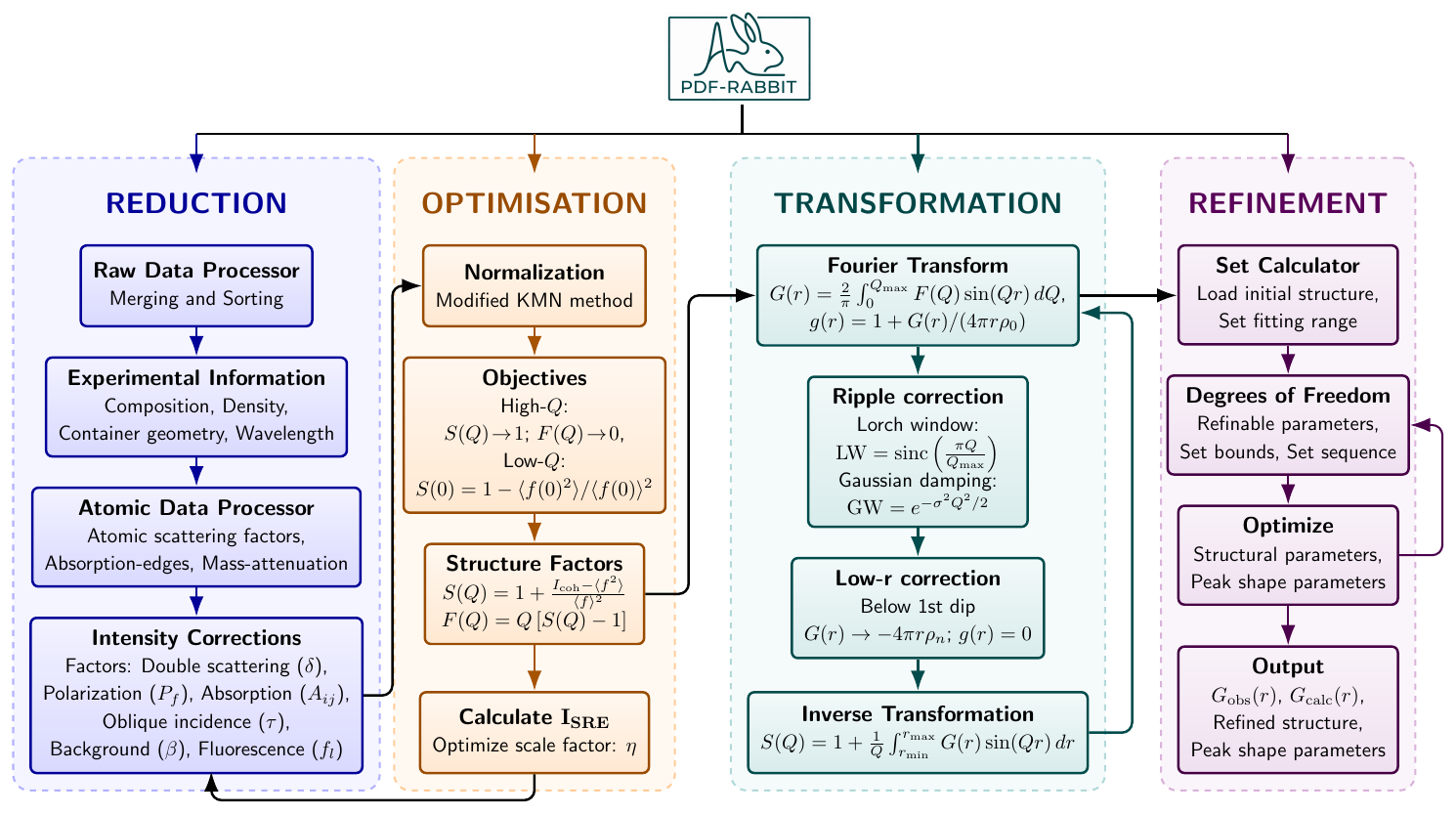}
    \caption{\textbf{Overview of the \textit{PDF-RABBIT} framework.}
    The automated workflow spans four stages: reduction, optimization, transformation, and refinement.
    Diffraction patterns from X-ray sources are first reduced through the standard angle-dependent intensity corrections.
    In the optimization stage, each trial $S(Q)$ and $F(Q)$ is compared with its asymptotic limits, and the correction parameters are adjusted until these limits are satisfied.
    The PDF is then obtained by Fourier transformation with low-$r$ correction to remove non-physical features below the first coordination peak, if necessary.
    Finally, a structural model is refined against the resulting PDF within the same framework.}
    \label{fig:overview}
\end{figure*}
\section{Discussion}
The PDF obtained from total scattering experiments serves as the most direct quantitative descriptor of local atomic structure~\cite{McGreevy1988, Proffen1999, Juhas2015, Anker2022, Klove2023, Sivaraman2020, Sivaraman2021b}.
\
The fidelity of a refined structural model is constrained by the accuracy of the experimental PDF, which depends directly on how strictly $S(Q)$ conforms to its physical asymptotic limits~\cite{Peterson2003}.
\
Satisfying these boundary conditions requires applying a series of multiplicative and additive angle-dependent corrections to raw total scattering data.
\
However, residual errors that escape data reduction can severely compromise structural modeling and lead to misinterpretations.
\
To address these challenges, the community has developed various empirical corrections---such as parasitic bending corrections~\cite{Petkov1989, Petkov2012}, detector efficiency corrections~\cite{Xiangyun2004, Skinner2012}, and ad hoc polynomial corrections~\cite{Juhas2013}---with free parameters adjusted manually through visual inspection.
\
This subjectivity is further compounded by differing correction philosophies, varying numbers of free parameters across methods, and strong inter-correlations among the parameters.
\
Consequently, the resulting PDFs vary significantly across workflows, giving rise to disparities in reproducibility~\cite{Gallington2023, Stubkjaer2025}.
\
Indeed, Kaplow~\textit{et al.}~\cite{Kaplow1965} cautioned over 60 years ago that such unquantified errors account for discrepancies among published datasets.
\
The authors~\cite{Kaplow1965} noted that these variations---combined with the lack of rigorous error analysis---render detailed structural interpretations questionable.
\\
\indent
This work demonstrates that multiple empirical parameters can be replaced by accounting for the residual intensity, $I_{\epsilon}$ [see Eq.~\eqref{eq:modified_kmn} and SM Fig.~S2].
\
Calculated from the atomic scattering factor, $I_{\epsilon}$ addresses the normalization problem at high $Q$, where data reduction is prone to residual errors~\cite{Skinner2012, Peterson2003, Kaplow1965}.
\
The magnitude of $I_{\epsilon}$ is governed by a single scaling factor, $\eta$, which depends on the instrument and measurement conditions (see Eq.~\eqref{eq:ise_definition} and SM Fig.~S3).
\
The advantage of this approach is evident in SM Fig.~S7.
\
Across all six materials, the resulting $F(Q)$ profiles show improvements over those obtained using the widely adopted ad hoc polynomial subtraction method~\cite{Chupas2003, Chupas2007, Juhas2013}.
\
For $\mathrm{W}$, whose Bragg reflections extend beyond the measured $Q$-range ($Q_{\max} = 37.62\,\text{\AA}^{-1}$), both methods produce nearly identical $F(Q)$ profiles.
\
Consequently, the present method is expected to generalize across diverse measurement conditions and material systems, including poorly crystallized materials, nanoparticles, glasses, and liquids.
\
With this approach, it is shown that $1\,\mathrm{s}$ measurements produce PDFs with fidelity equivalent to long-duration acquisitions (see Figs.~\ref{fig:time}--\ref{fig:fit}), as well as for multiphase systems containing minor impurity phases (see SM Fig.~S6).
\
The improved PDF profiles provide better insight into short-range structural features involving light elements, such as tetrahedral $\mathrm{Al\text{--}O}$ correlations in YAG, although obtained from X-ray scattering (see Fig~\ref{fig:yag}).
\
Similarly, with higher-fidelity PDFs, temperature-dependent changes in weak pairwise correlations, such as $\mathrm{S\text{--}S}$ in $\mathrm{Ag_2S}$, can also be more reliably resolved (see Fig~\ref{fig:Ag2sp}).
\\
\indent
The end-to-end PDF analysis developed in this study integrates both the traditional approach and additional corrections.
\
An overview of the \textit{PDF-RABBIT} framework is shown in Fig.~\ref{fig:overview}, which encompasses (i) reducing raw data to isolate sample-only intensity following standard corrections, (ii) correcting residual errors that escape these standard corrections, and (iii) performing exact $Q$-dependent X-ray local structure refinement, which is necessary for many compositions where pairwise scattering strengths differ significantly.
\
The framework is expected to accelerate local structure modeling, particularly in \textit{in situ} and \textit{operando} studies where high temporal resolution is critical to investigate the rapid local structural changes such as crystallization, phase transition, order-disorder-transition, evolution of competing phases and phase separation.
\begin{acknowledgments}
A.M. acknowledges support from JSPS KAKENHI Grant Number JP26K22866, the JSPS Program for Forming Japan's Peak Research Universities (J-PEAKS) Grant Number JPJS00420230001, and the Glass Basic Research Promotion Program from the Glass Industry Conference of Japan (GIC) and the New Glass Forum (NGF).
\
K.O. acknowledges support from the Japan Synchrotron Radiation Research Institute (JASRI) for synchrotron radiation experiments performed at SPring-8 (Proposal Nos. 2025A1842 and 2026A0202).
\end{acknowledgments}
\appendix
\section{Experimental}
\label{sec:exp}

High-purity powder samples of CeO$_2$, ZnO, TiO$_2$, Ni, Ti, W, and Ag$_2$S were obtained from Sigma-Aldrich and FUJIFILM Wako Pure Chemical Corporation.
\
A YAG single crystal was procured and ground into a fine powder before the synchrotron measurements.
\
High-energy X-ray total-scattering measurements were conducted in transmission geometry at beamlines BL13XU, BL04B2, and BL08W of SPring-8, Japan.
\
In all beamlines, the powder samples were sealed in cylindrical quartz capillaries.
\
Monochromatic incident X-ray energies were set to $60.06\,\mathrm{keV}$ at BL13XU, $112.7\,\mathrm{keV}$ at BL04B2, and $115.6\,\mathrm{keV}$ at BL08W.
\
Detailed descriptions of these beamline setups have been reported elsewhere~\cite{Kawaguchi2024, Yamada2026, Ohara2018}.

At BL13XU, room-temperature total-scattering data for CeO$_2$, ZnO, TiO$_2$, Ni, Ti, and W were acquired using a high-throughput diffractometer equipped with two-dimensional CdTe detectors.
\
At BL04B2, data for CeO$_2$, ZnO, and Ti were collected using a high-throughput dual-detector system spanning complementary scattering angles.
\
At BL08W, two-dimensional diffraction patterns of CeO$_2$ and ZnO were recorded using a 16-inch flat-panel detector (XRD1621 CN3, Varex Imaging).
\
Separate measurements on Ag$_2$S and YAG were performed at BL13XU at an incident X-ray energy of $59.95\,\mathrm{keV}$.
\
The Ag$_2$S powder was heated at a constant rate of $80\,\mathrm{K\,min^{-1}}$ to observe its structural phase transition.
\
The YAG sample was measured at room temperature.
\
Datasets from the ID31 (ESRF) and 6ID-D (APS) beamlines were collected from open repositories~\cite{omd_5f537s6_v1, omd_tjjnhkr_v1, Juhas2013, diffpy_pdfgetx3_examples} for validation.
\section{Theoretical}
\label{sec:theo}
\subsection{X-ray scattering factors of materials}
\label{subsec:xsf}
The atomic scattering factor is a complex quantity that describes the amplitude of a wave
scattered by an isolated atom,
\begin{equation}
    f(Q,E) = f(Q) + f^{\prime}(E) + i\,f^{\prime\prime}(E),
    \label{eq:ff}
\end{equation}
where $f^{\prime}(E)$ and $f^{\prime\prime}(E)$ are the anomalous dispersion
corrections~\cite{Cromer1970}, and $f(Q)$ is the atomic form factor~\cite{Waasmaier1995},
\begin{equation}
    f(Q) = \sum_{k=1}^{5} a_{k}\exp\!\left(-b_{k}
    \left(\frac{Q}{4\pi}\right)^{2}\right) + c,
    \label{eq:f0}
\end{equation}
with element-specific coefficients $a_{k}$, $b_{k}$, and $c$ tabulated by Waasmaier and
Kirfel~\cite{Waasmaier1995}. For a material containing multiple atomic species, the
composition-weighted mean-squared and squared-mean atomic scattering factors are given by
$\langle f^{2}\rangle = \sum_{\alpha} x_{\alpha}\,|f_{\alpha}(Q)|^{2}$ and
$\langle f\rangle^{2} = \bigl|\sum_{\alpha} x_{\alpha}\,f_{\alpha}(Q)\bigr|^{2}$,
respectively, where $x_{\alpha}$ is the atomic concentration
($\sum_{\alpha} x_{\alpha} = 1$) of species $\alpha$.
\
Their difference is known as Laue monotonic scattering,
\begin{equation}
L= \langle f^{2}\rangle - \langle f\rangle^{2},
\label{eq:laue}
\end{equation}
while $\langle f\rangle^{2}$ is the weighting factor of $S(Q)$ in Eq.\eqref{eq:So}.
\\
\\
The Compton scattering factor $C(Q)$ can likewise be expressed using tabulated
element-specific coefficients~\cite{Balyuzi1975},
\begin{equation}
    C(Q) = \sum_{k=1}^{5} a^{\prime}_{k}\exp\!\left(-b^{\prime}_{k}
    \left(\frac{Q}{4\pi}\right)^{2}\right) + c^{\prime}.
    \label{eq:comp}
\end{equation}
For a material containing multiple atomic species, $C_{\alpha}(Q)$ denotes the
Compton scattering factor for species $\alpha$, and the composition-weighted mean
Compton scattering factor is given by
\begin{equation}
    \langle C(Q) \rangle = \sum_{\alpha} x_{\alpha}\, C_{\alpha}(Q).
\end{equation}
The incoherent scattering intensity is calculated from the Compton scattering factor,
the electron recoil factor, and an empirical damping function as
\begin{equation}
    I_{\mathrm{incoh}} = \langle C(Q) \rangle
    \left(\frac{\lambda}{\lambda^{\prime}}\right)^{n} D(Q),
    \label{eq:incoh}
\end{equation}
where $(\lambda/\lambda^{\prime})^{n}$ is the Breit--Dirac recoil factor~\cite{Thijsse1984}, with
$\lambda^{\prime} = \lambda + 2(h/m_{e}c_{0})\sin^{2}\theta$.
The exponent $n$ depends on the detector type, with $n = 2$ for energy-integrating and
$n = 3$ for photon-counting detectors~\cite{Xiangyun2004}. The factor $D(Q)$ accounts for
the empirical damping of the Compton contribution and is represented by a Gaussian function,
$D(Q) = \exp(-b_{c}\,Q^{2})$~\cite{Kohara2007}.
\subsection{Automated calculation of \texorpdfstring{$I_\epsilon$}{Ieps}}
\label{subsec:auto_ie}
In principle, $I_\epsilon$ can be determined manually from the mismatch between $I_{\mathrm{n}}$ and the reference $I_{\mathrm{incoh}}+\langle f^{2}\rangle$ in the high-$Q$ region scaled by $\eta$, since $\langle f\rangle^{2}$ is fixed for a given composition.
\
However, manual adjustment may introduce subjective judgment.
\
In \textit{PDF-RABBIT}, $I_\epsilon$ is obtained by minimizing an objective function $\mathcal{L}$ that enforces the asymptotic limits of $S(Q)$ [Eq.~\eqref{eq:asym_limits}] via the MKMN relation [Eq.~\eqref{eq:modified_kmn}]:
\begin{equation}
    \mathcal{L} = \mathcal{L}_{\mathrm{HQ}} + \mathcal{L}_{\mathrm{LQ}}
    + \mathcal{L}_{\mathrm{reg}},
    \label{eq:loss_total}
\end{equation}
where $\mathcal{L}_{\mathrm{HQ}}$, $\mathcal{L}_{\mathrm{LQ}}$, and $\mathcal{L}_{\mathrm{reg}}$ represent the high-$Q$, low-$Q$, and regularization objectives for the standard correction factors [Eq.~\eqref{eq:Itotal}].
\\
\indent
At high-$Q$, $S(Q)\to 1$ and $F(Q)\to 0$, which follows from $\Delta I = I_{\mathrm{n}} - (I_{\mathrm{incoh}} + \langle f^{2}\rangle + I_{\epsilon}) \to 0$.
\
Enforcing only the mean is insufficient because $S(Q)$ can average to unity while still exhibiting a net slope.
\
Over the high-$Q$ window, $\mathcal{L}_{\mathrm{HQ}}$ is defined as
\begin{equation}
\mathcal{L}_{\mathrm{HQ}} =
\left.
\begin{aligned}
   &w_{1}\,\langle \Delta I^{2}\rangle + w_{2}\,\langle (S-1)^{2}\rangle + w_{3}\,\langle F^{2}\rangle \\
   &+ w_{4}\,\sigma_{S} + w_{5}\,\sigma_{F} \\
   &+ w_{6}\,\theta_{S}^{2} + w_{7}\,\theta_{F}^{2} \\
   &+ w_{8}\,R_{w}(S) + w_{9}\,R_{w}(F) + w_{10}\,R_{w}(I_{\mathrm{n}})
\end{aligned}
\right\}
\label{eq:loss_hi}
\end{equation}
where $\langle \Delta I^{2}\rangle$, $\langle (S-1)^{2}\rangle$, and $\langle F^{2}\rangle$ are the mean-square deviations, and $\sigma_{S}$ and $\sigma_{F}$ are the standard deviations.
\
The parameters $\theta_{S}$ and $\theta_{F}$ (in degrees) denote the slope angles of linear fits anchored at $S=1$ and $F=0$, while $R_{w}(S)$, $R_{w}(F)$, and $R_{w}(I_{\mathrm{n}})$ are the profile $R$-factors for $S(Q)$, $F(Q)$, and $I_{\mathrm{n}}$, respectively, defined as percentages:
\begin{equation}
\left.
\begin{aligned}
    R_{w}(S) &= 100\sqrt{\langle (S-1)^{2}\rangle}, \\[4pt]
    R_{w}(F) &= 100\sqrt{\dfrac{\sum F^{2}}{\sum Q^{2}}}, \\[4pt]
    R_{w}(I_{\mathrm{n}}) &= 100\sqrt{\dfrac{\sum (I_{\mathrm{n}}-I_{\mathrm{ref}})^{2}}
                            {\sum I_{\mathrm{ref}}^{2}}}
\end{aligned}
\right\}
\label{eq:rwp}
\end{equation}
where $I_{\mathrm{ref}}=\langle f^{2}\rangle+I_{\mathrm{incoh}}+I_{\epsilon}$ is the expected high-$Q$ intensity.
\\
\indent
$\mathcal{L}_{\mathrm{LQ}}$ enforces the low-$Q$ limit and the physical bounds $S \ge -1$, $I_{\mathrm{n}} \ge 0$, and $I_{\mathrm{sam}} \ge 0$,
\begin{equation}
\mathcal{L}_{\mathrm{LQ}} =
\begin{aligned}
   &w_{11}\,\big[S(Q_{\min})-S^{\mathrm{th}}(Q_{\min})\big]^{2} \\
   &+ w_{12}\sum\mathcal{M}(0,\,S+1)^{2} \\
   &+ w_{13}\sum\mathcal{M}(0,\,I_{\mathrm{n}})^{2} \\
   &+ w_{14}\sum\mathcal{M}(0,\,I_{\mathrm{sam}})^{2},
\end{aligned}
\label{eq:loss_lq}
\end{equation}
where $S^{\mathrm{th}}(Q_{\min})$ is the theoretical value from Eq.~\eqref{eq:asym_limits}, and $I_{\mathrm{sam}}$ is the sample scattering intensity.
\
Here, the minimum function $\mathcal{M}$ squares only unphysical values ($S < -1$, $I_{\mathrm{n}} < 0$, and $I_{\mathrm{sam}} < 0$).
\
Penalizing negative intensities prevents spurious satisfaction of the $S(Q_{\min})$ condition.
\\
\indent
$\mathcal{L}_{\mathrm{reg}}$ regularizes factors associated with standard corrections, such as the polarization factor,
\begin{equation}
\mathcal{L}_{\mathrm{reg}} =
\left.
\begin{aligned}
   &w_{15}\,(P_f-P_{0})^{2}
\end{aligned}
\right\}
\label{eq:loss_reg}
\end{equation}
where $P_f$ is the polarization factor and $P_{0}$ is its ideal value depending on the sample-detector orientation.
\
The weights $w_i$ ($i = 1,\dots,15$) set the relative importance of each objectives.
\section{Small-box modelling}
\label{sec:smbr}
Each Dirac delta $\delta(r-r_{ij})$ places an ideal, infinitely sharp peak at an interatomic distance $r_{ij}$, whereas a measured peak has a finite width set by the displacement of the atoms from their equilibrium positions, both static and thermal.
\
For an atom pair, this width is the projection of the two displacements onto the bond,
\begin{equation}
\sigma^{\mathrm{o}}_{ij}=\sqrt{\hat{\boldsymbol{r}}_{ij}^{\mathsf{T}}
\left(\mathbf{U}_i+\mathbf{U}_j\right)\hat{\boldsymbol{r}}_{ij}}\,,
\label{eq:sigma0}
\end{equation}
where $\mathbf{U}_i$ is the atomic displacement parameter (ADP) tensor of atom $i$ and $\hat{\boldsymbol{r}}_{ij}=(\boldsymbol{r}_i-\boldsymbol{r}_j)/r_{ij}$ is the unit vector along the bond.
\
This width does not stay constant with $r$.
\
At short range, neighbouring atoms move partly in phase, so their relative displacement---and hence the peak width---falls below $\sigma^{\mathrm{o}}_{ij}$, while at long range, statistical noise in the high-$Q$ region broadens the peaks.
\
Both trends are captured by
\begin{equation}
\sigma_{ij}=\sigma^{\mathrm{o}}_{ij}\sqrt{\,1-\frac{\delta_1}{r_{ij}}
-\frac{\delta_2}{r_{ij}^{2}}+\left(Q_{\mathrm{broad}}\,r_{ij}\right)^{2}\,}\,,
\label{eq:corr_mul}
\end{equation}
where $\delta_1$ and $\delta_2$ govern near-neighbour sharpening and $Q_{\mathrm{broad}}$ the noise-induced broadening at high $r$~\cite{Jeong1999, Farrow2007}.
\
While these widths are intrinsic to the structure, the measured PDF carries additional broadening~\cite{Coelho2015, ChaterTOPAS}.
\ 
For example a Lorch window~\cite{Lorch1969} contributes a constant Gaussian broadening with a full width at half maximum of $\pi/(Q_{\max}\ln 2)$~\cite{Coelho2015, ChaterTOPAS}, corresponding to a standard deviation of
\begin{equation}
\sigma_{\mathrm{w}}=\frac{\pi}{Q_{\max}\sqrt{8(\ln 2)^{3}}}\,.
\label{eq:sigmaL}
\end{equation}
Because this broadening contributions are independent, their variances sum in quadrature to give the total peak width~\cite{Gilbert2008}:
\begin{equation}
\sigma_{\mathrm{t}}=\sqrt{\,\sigma_{ij}^{2}+\sigma_{\mathrm{w}}^{2}\,}\,.
\label{eq:width_total}
\end{equation}
Each sharp delta in Eq.~\eqref{eq:gcalc} thereby becomes a normalised Gaussian of width $\sigma_{\mathrm{t}}$,
\begin{equation}
\delta(r-r_{ij})\;\longrightarrow\;
\frac{1}{\sigma_{\mathrm{t}}\sqrt{2\pi}}\,
e^{-(r-r_{ij})^{2}/2\sigma_{\mathrm{t}}^{2}}.
\label{eq:delta_to_gauss}
\end{equation}
Finally, finite reciprocal-space resolution damps peak amplitudes through the envelope $\gamma(r)=\exp[-\tfrac12(Q_{\mathrm{damp}}\,r)^{2}]$, where $Q_{\mathrm{damp}}$ is the resolution damping parameter.
\
The calculated PDF is then
\begin{equation}
G_{\mathrm{calc}}(r) = s\,\gamma(r)\,G_{\mathrm{o}}(r),
\label{eq:gcalc_final}
\end{equation}
where $s$ is an overall scale factor refined together with the structural and profile parameters by least-squares minimisation against the experimental $G_{obs}(r)$.
\
For a sample containing more than one phase, the calculated PDF is the fraction-weighted sum of the phase contributions.
\
Each phase $p$ supplies its own broadened reduced PDF $G_{\mathrm{o}p}(r)$, built from its structure through Eqs.~\eqref{eq:gcalc}--\eqref{eq:delta_to_gauss}, while the scale $s$ and the resolution damping $\gamma(r)$ are shared,
\begin{equation}
G_{\mathrm{calc}}(r)=s\,\gamma(r)\sum_{p} w_p\,G_{\mathrm{o}p}(r),
\qquad \sum_{p} w_p = 1,
\label{eq:gcalc_multiphase}
\end{equation}
where $w_p$ is the fraction of phase $p$.

\bibliography{apssamp}

@article{Gilbert2008,
author = "Gilbert, Benjamin",
title = "{Finite size effects on the real-space pair distribution function of nanoparticles}",
journal = "Journal of Applied Crystallography",
year = "2008",
volume = "41",
number = "3",
pages = "554--562",
month = "Jun",
doi = {10.1107/S0021889808007905},
}

@misc{SupplMater,
year = {2026},
	note = {See Supplemental Material at [URL will be inserted by publisher] for additional information on the extended data.}
}

@article{Kaplow1965,
  title = {Radial Density Functions for Liquid Mercury and Lead},
  author = {Kaplow, Roy and Strong, S. L. and Averbach, B. L.},
  journal = {Phys. Rev.},
  volume = {138},
  issue = {5A},
  pages = {A1336--A1345},
  numpages = {0},
  year = {1965},
  month = {May},
  publisher = {American Physical Society},
  doi = {10.1103/PhysRev.138.A1336},
}

@dataset{diffpy_pdfgetx3_examples,
	title        = {{PDFgetX3 Example Datasets}},
	author       = {Juh{\'a}s, Pavol and Davis, Timur and Farrow, Christopher L. and Billinge, Simon J. L.},
	year         = 2018,
	publisher    = {Trustees of Columbia University in the City of New York},
	doi          = {http://www.diffpy.org/doc/pdfgetx3/pdfgetx3-examples.zip},
	urldate      = {2026-11-17},
	note         = {Used under Columbia University Use License; accompanying datasets for PDFgetX3 (J. Appl. Cryst. 46, 560--566, 2013)},
	type         = {Data set}
}

@dataset{omd_5f537s6_v1,
	title        = {{CeO2}},
	author       = {{Momentum Transfer}},
	year         = 2026,
	publisher    = {Momentum Transfer Database},
	number       = {OMD-5F537S6},
	doi          = {https://app.momentum-transfer.com/database/entries/OMD-5F537S6},
	urldate      = {2026-11-17},
	note         = {Licensed under CC BY-NC 4.0},
	version      = 1,
	type         = {Data set}
}

@dataset{omd_tjjnhkr_v1,
	title        = {{ZnO}},
	author       = {{Momentum Transfer}},
	year         = 2026,
	publisher    = {Momentum Transfer Database},
	number       = {OMD-TJJNHKR},
	doi          = {https://app.momentum-transfer.com/database/entries/OMD-TJJNHKR},
	urldate      = {2026-11-17},
	note         = {Licensed under CC BY-NC 4.0},
	version      = 1,
	type         = {Data set}
}

@article{Chapman2005,
	title        = {{Direct Observation of a Transverse Vibrational Mechanism for Negative Thermal Expansion in Zn(CN)2:\hspace{0.167em} An Atomic Pair Distribution Function Analysis}},
	author       = {Chapman, Karena W. and Chupas, Peter J. and Kepert, Cameron J.},
	year         = 2005,
	journal      = {J. Am. Chem. Soc.},
	volume       = 127,
	number       = 44,
	pages        = {15630–15636},
	doi          = {10.1021/ja055197f},
	note         = {PMID: 16262430},
}

@article{Chupas2004,
	title        = {{Probing Local and Long-Range Structure Simultaneously:  An In Situ Study of the High-Temperature Phase Transition of α-AlF3}},
	author       = {Chupas, Peter J. and Chaudhuri, Santanu and Hanson, Jonathan C. and Qiu, Xiangyun and Lee, Peter L. and Shastri, Sarvjit D. and Billinge, Simon J. L. and Grey, Clare P.},
	year         = 2004,
	month        = {04},
	journal      = {J. Am. Chem. Soc.},
	volume       = 126,
	number       = 15,
	pages        = {4756--4757},
	doi          = {10.1021/ja031553n},
	issn         = {0002-7863},
}

@article{Drewitt2026,
	title        = {{Structure of liquid mercury at high pressure}},
	author       = {Drewitt, James W. E. and Turci, Francesco and Barnes, Adrian C. and Heinen, Benedict J. and Rogmann, Elena-Marie and Lord, Oliver T. and Wilson, Craig W. and Macleod, Simon G. and Kleppe, Annette K.},
	year         = 2026,
	month        = {May},
	journal      = {Phys. Rev. B},
	publisher    = {American Physical Society},
	volume       = 113,
	pages        = 174201,
	doi          = {10.1103/nffz-z1g8},
	issue        = 17,
	numpages     = 12
}

@article{Lappas2019,
	title        = {{Vacancy-Driven Noncubic Local Structure and Magnetic Anisotropy Tailoring in ${\mathrm{Fe}}_{x}\mathrm{O}\text{\ensuremath{-}}{\mathrm{Fe}}_{3\ensuremath{-}\ensuremath{\delta}}{\mathrm{O}}_{4}$ Nanocrystals}},
	author       = {Lappas, Alexandros and Antonaropoulos, George and Brintakis, Konstantinos and Vasilakaki, Marianna and Trohidou, Kalliopi N. and Iannotti, Vincenzo and Ausanio, Giovanni and Kostopoulou, Athanasia and Abeykoon, Milinda and Robinson, Ian K. and Bozin, Emil S.},
	year         = 2019,
	month        = {Nov},
	journal      = {Phys. Rev. X},
	publisher    = {American Physical Society},
	volume       = 9,
	pages        = {041044},
	doi          = {10.1103/PhysRevX.9.041044},
	issue        = 4,
	numpages     = 17
}

@article{voronko1975b,
	title        = {{Local Inhomogeneity of Garnet Crystals Doped with Rare-Earth Ions}},
	author       = {Voronko, Yu K and Sobol, AA},
	year         = 1975,
	journal      = {Phys. Status Solidi A},
	publisher    = {Wiley Online Library},
	volume       = 27,
	number       = 2,
	pages        = {657--663},
	doi          = {10.1002/pssa.2210270239}
}

@article{Voronko1975a,
	title        = {{Classification and analysis of the impurity ion clusters in Y3AI5O12}},
	author       = {Voronko, Yu. K. and Sobol, A. A.},
	year         = 1975,
	journal      = {Phys. Status Solidi A},
	volume       = 27,
	number       = 1,
	pages        = {257--263},
	doi          = {https://doi.org/10.1002/pssa.2210270130},
}

@article{Lupei1997,
	title        = {{X-ray and spectral characterization of defects in garnets}},
	author       = {A. Lupei and C. Stoicescu and V. Lupei},
	year         = 1997,
	journal      = {J. Cryst. Growth},
	volume       = 177,
	number       = 3,
	pages        = {207--210},
	doi          = {https://doi.org/10.1016/S0022-0248(96)01120-7},
	issn         = {0022-0248},
	url          = {https://www.sciencedirect.com/science/article/pii/S0022024896011207}
}

@article{Menzer1929,
	title        = {{XX. Die Kristallstruktur der Granate}},
	author       = {G. Menzer},
	year         = 1929,
	journal      = {Z. Kristallogr. Cryst. Mater.},
	volume       = 69,
	number       = {1-6},
	pages        = {300--396},
	doi          = {doi:10.1524/zkri.1929.69.1.300},
	lastchecked  = {2026-10-28}
}

@article{Svab1994,
	title        = {{A consistent formalism for partial structure functions}},
	author       = {Sv{\'{a}}b, E. and Hajdu, F.},
	year         = 1994,
	month        = {Feb},
	journal      = {J. Appl. Crystallogr.},
	volume       = 27,
	number       = 1,
	pages        = {25--28},
	doi          = {10.1107/S0021889893006284},
}

@article{Simonnin2020,
	title        = {{Phase Transition and Liquid-like Superionic Conduction in Ag2S}},
	author       = {Simonnin, Pauline and Sassi, Michel and Gilbert, Benjamin and Charlet, Laurent and Rosso, Kevin M.},
	year         = 2020,
	month        = {05},
	journal      = {J. Phys. Chem. C},
	volume       = 124,
	number       = 18,
	pages        = {10150--10158},
	doi          = {10.1021/acs.jpcc.0c00260},
	issn         = {1932-7447},
}

@article{Hsing2024,
	title        = {{Exploring diffusion behavior of superionic materials using machine-learning interatomic potentials}},
	author       = {Hsing, Cheng-Rong and Nguyen, Duc-Long and Wei, Ching-Ming},
	year         = 2024,
	month        = {Apr},
	journal      = {Phys. Rev. Mater.},
	publisher    = {American Physical Society},
	volume       = 8,
	pages        = {043806},
	doi          = {10.1103/PhysRevMaterials.8.043806},
	issue        = 4,
	numpages     = 13
}

@article{Wang2015,
	title        = {{Design principles for solid-state lithium superionic conductors}},
	author       = {Wang, Yan and Richards, William Davidson and Ong, Shyue Ping and Miara, Lincoln J. and Kim, Jae Chul and Mo, Yifei and Ceder, Gerbrand},
	year         = 2015,
	month        = {Oct},
	day          = {01},
	journal      = {Nat. Mater.},
	volume       = 14,
	number       = 10,
	pages        = {1026--1031},
	doi          = {10.1038/nmat4369},
	issn         = {1476-4660},
}

@article{Lupei2016,
	title        = {{Nd:YAG at its 50th anniversary: Still to learn}},
	author       = {V. Lupei and A. Lupei},
	year         = 2016,
	journal      = {J. Lumin.},
	volume       = 169,
	pages        = {426--439},
	doi          = {https://doi.org/10.1016/j.jlumin.2015.04.018},
	issn         = {0022-2313},
	url          = {https://www.sciencedirect.com/science/article/pii/S0022231315002094},
	note         = {The 17th International Conference on Luminescence and Optical Spectroscopy of Condensed Matter (ICL'14)}
}

@article{Mirolo02026,
	title        = {{ID31 Beamline of ESRF: The Ultimate Tool for Operando Characterization of Electrocatalytic Systems}},
	author       = {Marta Mirolo and Helena Isern and Florian Rusello and Valentin Vinci and Niklas H. Deissler and Martha Stando and Stefanie Punke and Julie Ruellou and Veijo Honkimaki and Jakub Drnec},
	year         = 2026,
	journal      = {Synchrotron Radiat. News},
	publisher    = {Taylor \& Francis},
	volume       = 39,
	number       = 1,
	pages        = {10--17},
	doi          = {10.1080/08940886.2026.2627161},
}

@article{Dobrzycki2004,
	title        = {{Structure of YAG Crystals Doped/Substituted with Erbium and Ytterbium}},
	author       = {Dobrzycki, {\L}ukasz and Bulska, Ewa and Pawlak, Dorota Anna and Frukacz, Zygmunt and Wo{\'z}niak, Krzysztof},
	year         = 2004,
	month        = 10,
	journal      = {Inorg. Chem.},
	volume       = 43,
	number       = 24,
	pages        = {7656--7664},
	doi          = {10.1021/ic049920z},
	issn         = {0020-1669},
}

@misc{ChaterTOPAS,
	title        = {{{TOPAS} {PDF} macros}},
	author       = {Chater, Philip A.},
	year         = 2020,
	note         = {Accessed 2026-08-24},
	howpublished = {\url{https://github.com/pachater/topas}}
}

@article{Coelho2015,
	title        = {{Fast synthesis and refinement of the atomic pair distribution function}},
	author       = {Coelho, Alan A. and Chater, Philip A. and Kern, Arnt},
	year         = 2015,
	journal      = {J. Appl. Crystallogr.},
	volume       = 48,
	number       = 3,
	pages        = {869--875},
	doi          = {10.1107/S1600576715007487}
}

@article{Lorch1969,
	title        = {{Neutron diffraction by germania, silica and radiation-damaged silica glasses}},
	author       = {E Lorch},
	year         = 1969,
	month        = {feb},
	journal      = {J. Phys. C: Solid State Phys.},
	publisher    = {},
	volume       = 2,
	number       = 2,
	pages        = 229,
	doi          = {10.1088/0022-3719/2/2/305},
}

@article{Jeong1999,
	title        = {{Measuring Correlated Atomic Motion Using {X}-ray Diffraction}},
	author       = {Jeong, I.-K. and Proffen, Th. and Mohiuddin-Jacobs, F. and Billinge, S. J. L.},
	year         = 1999,
	journal      = {J. Phys. Chem. A},
	volume       = 103,
	number       = 7,
	pages        = {921--924},
	doi          = {10.1021/jp9836978}
}

@article{Warren1936,
	title        = {{Fourier Analysis of {X}-Ray Patterns of Vitreous {SiO$_2$} and {B$_2$O$_3$}}},
	author       = {Warren, B. E. and Krutter, H. and Morningstar, O.},
	year         = 1936,
	journal      = {J. Am. Ceram. Soc.},
	volume       = 19,
	number       = {1--12},
	pages        = {202--206},
	doi          = {10.1111/j.1151-2916.1936.tb19822.x}
}

@article{Neder2020,
	title        = {{Exact and fast calculation of the X-ray pair distribution function}},
	author       = {Neder, Reinhard B. and Proffen, Thomas},
	year         = 2020,
	month        = {Jun},
	journal      = {J. Appl. Crystallogr.},
	volume       = 53,
	number       = 3,
	pages        = {710–721},
	doi          = {10.1107/S1600576720004616},
}

@article{Lupei1995,
	title        = {{High-resolution optical spectroscopy of YAG:Nd: A test for structural and distribution models}},
	author       = {Lupei, V. and Lupei, A. and Tiseanu, C. and Georgescu, S. and Stoicescu, C. and Nanau, P. M.},
	year         = 1995,
	month        = {Jan},
	journal      = {Phys. Rev. B},
	publisher    = {American Physical Society},
	volume       = 51,
	pages        = {8–17},
	doi          = {10.1103/PhysRevB.51.8},
	issue        = 1,
	numpages     = {0}
}

@article{Dong1991,
	title        = {{Noncubic symmetry in garnet structures studied using extended x-ray-absorption fine-structure spectra}},
	author       = {Dong, Jun and Lu, Kunquan},
	year         = 1991,
	month        = {Apr},
	journal      = {Phys. Rev. B},
	publisher    = {American Physical Society},
	volume       = 43,
	pages        = {8808–8821},
	doi          = {10.1103/PhysRevB.43.8808},
	issue        = 11,
	numpages     = {0}
}

@article{Chenavas1978,
	title        = {{On the crystal symmetry of the garnet structurE}},
	author       = {J. Chenavas and J.C. Joubert and M. Marezio and B. Ferrand},
	year         = 1978,
	journal      = {J. Less-Common Met.},
	volume       = 62,
	pages        = {373–380},
	doi          = {https://doi.org/10.1016/0022-5088(78)90051-6},
	issn         = {0022-5088},
	url          = {https://www.sciencedirect.com/science/article/pii/0022508878900516}
}

@article{Zhu2021,
	title        = {{Bridging Structural Inhomogeneity to Functionality: Pair Distribution Function Methods for Functional Materials Development}},
	author       = {Zhu, He and Huang, Yalan and Ren, Jincan and Zhang, Binghao and Ke, Yubin and Jen, Alex K.-Y. and Zhang, Qiang and Wang, Xun-Li and Liu, Qi},
	year         = 2021,
	journal      = {Adv. Sci.},
	volume       = 8,
	number       = 6,
	pages        = 2003534,
	doi          = {https://doi.org/10.1002/advs.202003534},
}

@article{Brix2025,
	title        = {{Unraveling the Crystal Structures of Ag2Ch (Ch = S, Se, Te) via Simultaneous X-Ray Diffraction and Total Scattering}},
	author       = {B. Brix, Marius V. and Kløve, Magnus N. and Stubkjær, Rasmus B. and Kato, Kenichi and Iversen, Bo B.},
	year         = 2025,
	month        = {07},
	journal      = {J. Am. Chem. Soc.},
	volume       = 147,
	number       = 29,
	pages        = {25858–25870},
	doi          = {10.1021/jacs.5c07875},
	issn         = {0002-7863},
}

@article{Kappel2025,
	title        = {{Exploring X-ray total scattering and pair distribution functions for local structure analysis of single-atom catalysts on polymeric supports}},
	author       = {Isabella Kappel and Maxwell W. Terban and Maurice Vennewald and Nina M. Sackers and Andree Iemhoff and Janine C. Baums and Sebastian Leiting and Martin Etter and Peter J.C. Hausoul and Regina Palkovits and Claudia Weidenthaler},
	year         = 2025,
	journal      = {Mater. Today Chem.},
	volume       = 47,
	pages        = 102776,
	doi          = {https://doi.org/10.1016/j.mtchem.2025.102776},
	issn         = {2468-5194},
	url          = {https://www.sciencedirect.com/science/article/pii/S2468519425002666}
}

@article{Peterson2003,
	title        = {{Improved measures of quality for the atomic pair distribution function}},
	author       = {Peterson, Peter F. and Bo{ž}in, Emil S. and Proffen, Thomas and Billinge, Simon J. L.},
	year         = 2003,
	month        = {Feb},
	journal      = {J. Appl. Crystallogr.},
	volume       = 36,
	number       = 1,
	pages        = {53–64},
	doi          = {10.1107/S0021889802018708},
}

@article{Faber1965,
	title        = {{A theory of the electrical properties of liquid metals}},
	author       = {T. E. Faber and J. M. Ziman},
	year         = 1965,
	journal      = {Philos. Mag.},
	publisher    = {Taylor & Francis},
	volume       = 11,
	number       = 109,
	pages        = {153–173},
	doi          = {10.1080/14786436508211931},
}

@article{Kim2015,
	title        = {{Direct observation of bond formation in solution with femtosecond X-ray scattering}},
	author       = {Kim, Kyung Hwan and Kim, Jong Goo and Nozawa, Shunsuke and Sato, Tokushi and Oang, Key Young and Kim, Tae Wu and Ki, Hosung and Jo, Junbeom and Park, Sungjun and Song, Changyong and Sato, Takahiro and Ogawa, Kanade and Togashi, Tadashi and Tono, Kensuke and Yabashi, Makina and Ishikawa, Tetsuya and Kim, Joonghan and Ryoo, Ryong and Kim, Jeongho and Ihee, Hyotcherl and Adachi, Shin-ichi},
	year         = 2015,
	month        = {Feb},
	day          = {01},
	journal      = {Nature},
	volume       = 518,
	number       = 7539,
	pages        = {385–389},
	doi          = {10.1038/nature14163},
	issn         = {1476-4687},
}

@article{Kraus2025,
	title        = {{The structure of liquid carbon elucidated by in situ X-ray diffraction}},
	author       = {Kraus, D. and Rips, J. and Sch{\"o}rner, M. and Stevenson, M. G. and Vorberger, J. and Ranjan, D. and L{\"u}tgert, J. and Heuser, B. and Eggert, J. H. and Liermann, H.-P. and Oleynik, I. I. and Pandolfi, S. and Redmer, R. and Sollier, A. and Strohm, C. and Volz, T. J. and Albertazzi, B. and Ali, S. J. and Antonelli, L. and B{\"a}htz, C. and Ball, O. B. and Banerjee, S. and Belonoshko, A. B. and Bolme, C. A. and Bouffetier, V. and Briggs, R. and Buakor, K. and Butcher, T. and Cerantola, V. and Chantel, J. and Coleman, A. L. and Collier, J. and Collins, G. W. and Comley, A. J. and Cowan, T. E. and Cristoforetti, G. and Cynn, H. and Descamps, A. and Di Cicco, A. and Di Dio Cafiso, S. and Dorchies, F. and Duff, M. J. and Dwivedi, A. and Edwards, C. and Errandonea, D. and Galitskiy, S. and Galtier, E. and Ginestet, H. and Gizzi, L. and Gleason, A. and G{\"o}de, S. and Gonzalez, J. M. and Gorman, M. G. and Harmand, M. and Hartley, N. J. and Heighway, P. G. and Hernandez-Gomez, C. and Higginbotham, A. and H{\"o}ppner, H. and Husband, R. J. and Hutchinson, T. M. and Hwang, H. and Keen, D. A. and Kim, J. and Koester, P. and Kon{\^o}pkov{\'a}, Z. and Krygier, A. and Labate, L. and Laso Garcia, A. and Lazicki, A. E. and Lee, Y. and Mason, P. and Masruri, M. and Massani, B. and McBride, E. E. and McHardy, J. D. and McGonegle, D. and McGuire, C. and McWilliams, R. S. and Merkel, S. and Morard, G. and Nagler, B. and Nakatsutsumi, M. and Nguyen-Cong, K. and Norton, A.-M. and Ozaki, N. and Otzen, C. and Peake, D. J. and Pelka, A. and Pereira, K. A. and Phillips, J. P. and Prescher, C. and Preston, T. R. and Randolph, L. and Ravasio, A. and Santamaria-Perez, D. and Savage, D. J. and Sch{\"o}lmerich, M. and Schwinkendorf, J.-P. and Singh, S. and Smith, J. and Smith, R. F. and Spear, J. and Spindloe, C. and Suer, T.-A. and Tang, M. and Toncian, M. and Toncian, T. and Tracy, S. J. and Trapananti, A. and Vennari, C. E. and Vinci, T. and Tyldesley, M. and Vogel, S. C. and Walsh, J. P. S. and Wark, J. S. and Willman, J. T. and Wollenweber, L. and Zastrau, U. and Brambrink, E. and Appel, K. and McMahon, M. I.},
	year         = 2025,
	month        = {Jun},
	day          = {01},
	journal      = {Nature},
	volume       = 642,
	number       = 8067,
	pages        = {351–355},
	doi          = {10.1038/s41586-025-09035-6},
	issn         = {1476-4687},
}

@article{Keen2015,
	title        = {{The crystallography of correlated disorder}},
	author       = {Keen, David A. and Goodwin, Andrew L.},
	year         = 2015,
	month        = {May},
	day          = {01},
	journal      = {Nature},
	volume       = 521,
	number       = 7552,
	pages        = {303–309},
	doi          = {10.1038/nature14453},
	issn         = {1476-4687},
}

@article{Hao2014,
	title        = {{Capturing metastable structures during high-rate cycling of LiFePO<sub>4</sub> nanoparticle electrodes}},
	author       = {Hao Liu  and Fiona C. Strobridge  and Olaf J. Borkiewicz  and Kamila M. Wiaderek  and Karena W. Chapman  and Peter J. Chupas  and Clare P. Grey},
	year         = 2014,
	journal      = {Science},
	volume       = 344,
	number       = 6191,
	pages        = 1252817,
	doi          = {10.1126/science.1252817},
}

@article{Hu2013,
	title        = {{Origin of additional capacities in metal oxide lithium-ion battery electrodes}},
	author       = {Hu, Yan-Yan and Liu, Zigeng and Nam, Kyung-Wan and Borkiewicz, Olaf J. and Cheng, Jun and Hua, Xiao and Dunstan, Matthew T. and Yu, Xiqian and Wiaderek, Kamila M. and Du, Lin-Shu and Chapman, Karena W. and Chupas, Peter J. and Yang, Xiao-Qing and Grey, Clare P.},
	year         = 2013,
	month        = {Dec},
	day          = {01},
	journal      = {Nat. Mater.},
	volume       = 12,
	number       = 12,
	pages        = {1130–1136},
	doi          = {10.1038/nmat3784},
	issn         = {1476-4660},
}

@article{Chapman2016,
	title        = {{Emerging operando and x-ray pair distribution function methods for energy materials development}},
	author       = {Chapman, Karena W.},
	year         = 2016,
	month        = {Mar},
	day          = {01},
	journal      = {MRS Bull.},
	volume       = 41,
	number       = 3,
	pages        = {231–240},
	doi          = {10.1557/mrs.2016.26},
	issn         = {1938-1425},
}

@article{Stratford2017,
	title        = {{Investigating Sodium Storage Mechanisms in Tin Anodes: A Combined Pair Distribution Function Analysis, Density Functional Theory, and Solid-State NMR Approach}},
	author       = {Stratford, Joshua M. and Mayo, Martin and Allan, Phoebe K. and Pecher, Oliver and Borkiewicz, Olaf J. and Wiaderek, Kamila M. and Chapman, Karena W. and Pickard, Chris J. and Morris, Andrew J. and Grey, Clare P.},
	year         = 2017,
	journal      = {J. Am. Chem. Soc.},
	volume       = 139,
	number       = 21,
	pages        = {7273–7286},
	doi          = {10.1021/jacs.7b01398},
	note         = {PMID: 28471174},
}

@article{Fletcher2021,
	title        = {{Uniform structural phase transition in ${\mathrm{V}}_{2}{\mathrm{O}}_{3}$ without short-range distortions of the local structure}},
	author       = {Fletcher, Ethan R. A. and Higashi, Kentaro and Kalcheim, Yoav and Kageyama, Hiroshi and Frandsen, Benjamin A.},
	year         = 2021,
	month        = {Nov},
	journal      = {Phys. Rev. B},
	publisher    = {American Physical Society},
	volume       = 104,
	pages        = 184115,
	doi          = {10.1103/PhysRevB.104.184115},
	issue        = 18,
	numpages     = 7
}

@article{Singh2021,
	title        = {{Pair distribution function study of ${\mathrm{Ni}}_{2}\mathrm{Mn}\mathrm{Ga}$ magnetic shape memory alloy: Evidence for the precursor state of the premartensite phase}},
	author       = {Singh, Anupam K. and Singh, Sanjay and Pandey, Dhananjai},
	year         = 2021,
	month        = {Aug},
	journal      = {Phys. Rev. B},
	publisher    = {American Physical Society},
	volume       = 104,
	pages        = {064110},
	doi          = {10.1103/PhysRevB.104.064110},
	issue        = 6,
	numpages     = 12
}

@article{Griffiths2024,
	title        = {{Resolving length-scale-dependent transient disorder through an ultrafast phase transition}},
	author       = {Griffiths, Jack and Suzana, Ana F. and Wu, Longlong and Marks, Samuel D. and Esposito, Vincent and Boutet, S{\'e}bastien and Evans, Paul G. and Mitchell, J. F. and Dean, Mark P. M. and Keen, David A. and Robinson, Ian and Billinge, Simon J. L. and Bozin, Emil S.},
	year         = 2024,
	month        = {Aug},
	day          = {01},
	journal      = {Nat. Mater.},
	volume       = 23,
	number       = 8,
	pages        = {1041–1047},
	doi          = {10.1038/s41563-024-01927-8},
	issn         = {1476-4660},
}

@article{Stubkjaer2025,
	title        = {{Reliability of pair distribution function analysis in {\it in situ} experiments}},
	author       = {Stubkj{\ae}r, Rasmus Baden and Kl{\o}ve, Magnus and Bertelsen, Andreas and Borup, Anders B{\ae}k and Roelsgaard, Martin and Iversen, Bo Brummerstedt},
	year         = 2025,
	month        = {Apr},
	journal      = {J. Appl. Crystallogr.},
	volume       = 58,
	number       = 2,
	pages        = {495–503},
	doi          = {10.1107/S1600576725001694},
}

@article{Billinge2007,
	title        = {{The Problem with Determining Atomic Structure at the Nanoscale}},
	author       = {Simon J. L. Billinge  and Igor Levin},
	year         = 2007,
	journal      = {Science},
	volume       = 316,
	number       = 5824,
	pages        = {561–565},
	doi          = {10.1126/science.1135080},
}

@article{Ohara2018,
	title        = {{Time-resolved pair distribution function analysis of~disordered materials on beamlines BL04B2 and BL08W at SPring-8}},
	author       = {Ohara, Koji and Tominaka, Satoshi and Yamada, Hiroki and Takahashi, Masakuni and Yamaguchi, Hiroshi and Utsuno, Futoshi and Umeki, Takashi and Yao, Atsushi and Nakada, Kengo and Takemoto, Michitaka and Hiroi, Satoshi and Tsuji, Naruki and Wakihara, Toru},
	year         = 2018,
	month        = {Nov},
	journal      = {J. Synchrotron Radiat.},
	volume       = 25,
	number       = 6,
	pages        = {1627–1633},
	doi          = {10.1107/S1600577518011232},
}

@article{Kohara2007,
	title        = {{Structural studies of disordered materials using high-energy x-ray diffraction from ambient to extreme conditions}},
	author       = {Kohara, Shinji and Itou, Masayoshi and Suzuya, Kentaro and Inamura, Yasuhiro and Sakurai, Yoshiharu and Ohishi, Yasuo and Takata, Masaki},
	year         = 2007,
	month        = {nov},
	journal      = {J. Phys.: Condens. Matter},
	volume       = 19,
	number       = 50,
	pages        = 506101,
	doi          = {10.1088/0953-8984/19/50/506101},
}

@article{Kohara2004,
	title        = {{Glass Formation at the Limit of Insufficient Network Formers}},
	author       = {S. Kohara  and K. Suzuya  and K. Takeuchi  and C.-K. Loong  and M. Grimsditch  and J. K. R. Weber  and J. A. Tangeman  and T. S. Key},
	year         = 2004,
	journal      = {Science},
	volume       = 303,
	number       = 5664,
	pages        = {1649–1652},
	doi          = {10.1126/science.1095047},
}

@article{Chupas2003,
	title        = {{Rapid-acquisition pair distribution function (RA-PDF) analysis}},
	author       = {Chupas, Peter J. and Qiu, Xiangyun and Hanson, Jonathan C. and Lee, Peter L. and Grey, Clare P. and Billinge, Simon J. L.},
	year         = 2003,
	month        = {Dec},
	journal      = {J. Appl. Crystallogr.},
	volume       = 36,
	number       = 6,
	pages        = {1342–1347},
	doi          = {10.1107/S0021889803017564},
}

@article{Chupas2007,
	title        = {{Applications of an amorphous silicon-based area detector for high-resolution, high-sensitivity and fast time-resolved pair distribution function measurements}},
	author       = {Chupas, Peter J. and Chapman, Karena W. and Lee, Peter L.},
	year         = 2007,
	month        = {Jun},
	journal      = {J. Appl. Crystallogr.},
	volume       = 40,
	number       = 3,
	pages        = {463–470},
	doi          = {10.1107/S0021889807007856},
}

@article{Allan2016,
	title        = {{Tracking Sodium-Antimonide Phase Transformations in Sodium-Ion Anodes: Insights from Operando Pair Distribution Function Analysis and Solid-State NMR Spectroscopy}},
	author       = {Allan, Phoebe K. and Griffin, John M. and Darwiche, Ali and Borkiewicz, Olaf J. and Wiaderek, Kamila M. and Chapman, Karena W. and Morris, Andrew J. and Chupas, Peter J. and Monconduit, Laure and Grey, Clare P.},
	year         = 2016,
	journal      = {J. Am. Chem. Soc.},
	volume       = 138,
	number       = 7,
	pages        = {2352–2365},
	doi          = {10.1021/jacs.5b13273},
	note         = {PMID: 26824406},
}

@article{Sapnik2025,
	title        = {{High-quality ultra-fast total scattering and pair distribution function data using an X-ray free-electron laser}},
	author       = {Sapnik, Adam F. and Chater, Philip A. and Keeble, Dean S. and Evans, John S. O. and Bertolotti, Federica and Guagliardi, Antonietta and St{\o}ckler, Lise J. and Harbourne, Elodie A. and Borup, Anders B. and Silberg, Rebecca S. and Descamps, Adrien and Prescher, Clemens and Klee, Benjamin D. and Phelipeau, Axel and Ullah, Imran and Medina, K{á}rel G. and Bird, Tobias A. and Kaznelson, Viktoria and Lynn, William and Goodwin, Andrew L. and Iversen, Bo B. and Crepisson, Celine and Bozin, Emil S. and Jensen, Kirsten M. {\O}. and McBride, Emma E. and Neder, Reinhard B. and Robinson, Ian and Wark, Justin S. and Andrzejewski, Micha{\l} and Boesenberg, Ulrike and Brambrink, Erik and Camarda, Carolina and Cerantola, Valerio and Goede, Sebastian and H{ö}ppner, Hauke and Humphries, Oliver S. and Konopkova, Zuzana and Kujala, Naresh and Michelat, Thomas and Nakatsutsumi, Motoaki and Pelka, Alexander and Preston, Thomas R. and Randolph, Lisa and Roeper, Michael and Schmidt, Andreas and Strohm, Cornelius and Tang, Minxue and Talkovski, Peter and Zastrau, Ulf and Appel, Karen and Keen, David A.},
	year         = 2025,
	month        = {Sep},
	journal      = {IUCrJ},
	volume       = 12,
	number       = 5,
	pages        = {531–547},
	doi          = {10.1107/S205225252500538X},
}

@article{Vaughan2020,
	title        = {{ID15A at the ESRF {–} a beamline for high speed {\it operando} X-ray diffraction, diffraction tomography and total scattering}},
	author       = {Vaughan, Gavin B. M. and Baker, Robert and Barret, Raymond and Bonnefoy, Julien and Buslaps, Thomas and Checchia, Stefano and Duran, Denis and Fihman, Francois and Got, Pierrick and Kieffer, Jer{ô}me and Kimber, Simon A. J. and Martel, Keith and Morawe, Christian and Mottin, Denis and Papillon, Emanuel and Petitdemange, S{é}bastien and Vamvakeros, Antonios and Vieux, Jean-Phillipe and Di Michiel, Marco},
	year         = 2020,
	month        = {Mar},
	journal      = {J. Synchrotron Radiat.},
	volume       = 27,
	number       = 2,
	pages        = {515–528},
	doi          = {10.1107/S1600577519016813},
}

@article{DAngelo2023,
	title        = {{Total scattering measurements at the Australian Synchrotron Powder Diffraction beamline: capabilities and limitations}},
	author       = {D'Angelo, Anita M. and Brand, Helen E. A. and Mitchell, Valerie D. and Hamilton, Jessica L. and Oldfield, Daniel and Liu, Amelia C. Y. and Gu, Qinfen},
	year         = 2023,
	month        = {Mar},
	journal      = {J. Synchrotron Radiat.},
	volume       = 30,
	number       = 2,
	pages        = {327–339},
	doi          = {10.1107/S1600577522011614},
}

@article{Kawaguchi2024,
	title        = {{High-throughput and high-resolution powder X-ray diffractometer consisting of six sets of 2D CdTe detectors with variable sample-to-detector distance and innovative automation system}},
	author       = {Kawaguchi, Shogo and Kobayashi, Shintaro and Yamada, Hiroki and Ashitani, Hirotaka and Takemoto, Michitaka and Imai, Yasuhiko and Hatsui, Takaki and Sugimoto, Kunihisa and Sakata, Osami},
	year         = 2024,
	month        = {Jul},
	journal      = {J. Synchrotron Radiat.},
	volume       = 31,
	number       = 4,
	pages        = {955–967},
	doi          = {10.1107/S1600577524003539},
}

@article{Yamada2022,
	title        = {{Fully automated measurement system for temperature-dependent X-ray total scattering at beamline BL04B2 at SPring-8}},
	author       = {Yamada, Hiroki and Nakada, Kengo and Takemoto, Michitaka and Ohara, Koji},
	year         = 2022,
	month        = {Mar},
	journal      = {J. Synchrotron Radiat.},
	volume       = 29,
	number       = 2,
	pages        = {549–554},
	doi          = {10.1107/S1600577521013527},
}

@article{Sheng2006,
	title        = {{Atomic packing and short-to-medium-range order in metallic glasses}},
	author       = {Sheng, H. W. and Luo, W. K. and Alamgir, F. M. and Bai, J. M. and Ma, E.},
	year         = 2006,
	month        = {Jan},
	day          = {01},
	journal      = {Nature},
	volume       = 439,
	number       = 7075,
	pages        = {419–425},
	doi          = {10.1038/nature04421},
	issn         = {1476-4687},
}

@article{Kohara2014,
	title        = {{Atomic and electronic structures of an extremely fragile liquid}},
	author       = {Kohara, Shinji and Akola, Jaakko and Patrikeev, Leonid and Ropo, Matti and Ohara, Koji and Itou, Masayoshi and Fujiwara, Akihiko and Yahiro, Jumpei and Okada, Junpei T. and Ishikawa, Takehiko and Mizuno, Akitoshi and Masuno, Atsunobu and Watanabe, Yasuhiro and Usuki, Takeshi},
	year         = 2014,
	month        = {Dec},
	day          = 18,
	journal      = {Nat. Commun.},
	volume       = 5,
	number       = 1,
	pages        = 5892,
	doi          = {10.1038/ncomms6892},
	issn         = {2041-1723},
}

@article{Yamada2026,
	title        = {{High-throughput X-ray total scattering measurement system at BL04B2 of SPring-8}},
	author       = {Yamada, Hiroki and Shimono, Seiya and Kawaguchi, Shogo and Ohara, Koji and Watanabe, Kei and Takemoto, Michitaka and Tseng, Jo-chi and Takahashi, Masakuni and Sada, Yuki and Yamazaki, Hiroshi and Ohashi, Haruhiko and Imai, Yasuhiko and Hatsui, Takaki and Inoue, Ichiro and Kimura, Shigeru and Sugimoto, Kunihisa and Yabashi, Makina and Sakata, Osami and Higo, Yuji and Tamasaku, Kenji},
	year         = 2026,
	month        = {Mar},
	journal      = {J. Synchrotron Radiat.},
	volume       = 33,
	number       = 2,
	pages        = {516–522},
	doi          = {10.1107/S1600577525011294},
}

@article{Sivaraman2020,
	title        = {{Machine-learned interatomic potentials by active learning: amorphous and liquid hafnium dioxide}},
	author       = {Sivaraman, Ganesh and Krishnamoorthy, Anand Narayanan and Baur, Matthias and Holm, Christian and Stan, Marius and Cs{\'a}nyi, G{\'a}bor and Benmore, Chris and V{\'a}zquez-Mayagoitia, {\'A}lvaro},
	year         = 2020,
	month        = {Jul},
	day          = 23,
	journal      = {npj Comput. Mater.},
	volume       = 6,
	number       = 1,
	pages        = 104,
	doi          = {10.1038/s41524-020-00367-7},
	issn         = {2057-3960},
}

@article{Sivaraman2021b,
	title        = {{Experimentally Driven Automated Machine-Learned Interatomic Potential for a Refractory Oxide}},
	author       = {Sivaraman, Ganesh and Gallington, Leighanne and Krishnamoorthy, Anand Narayanan and Stan, Marius and Cs\'anyi, G\'abor and V\'azquez-Mayagoitia, \'Alvaro and Benmore, Chris J.},
	year         = 2021,
	month        = {Apr},
	journal      = {Phys. Rev. Lett.},
	publisher    = {American Physical Society},
	volume       = 126,
	pages        = 156002,
	doi          = {10.1103/PhysRevLett.126.156002},
	issue        = 15,
	numpages     = 7
}

@article{Terban2022,
	title        = {{Structural Analysis of Molecular Materials Using the Pair Distribution Function}},
	author       = {Terban, Maxwell W. and Billinge, Simon J. L.},
	year         = 2022,
	journal      = {Chem. Rev.},
	volume       = 122,
	number       = 1,
	pages        = {1208–1272},
	doi          = {10.1021/acs.chemrev.1c00237},
	note         = {PMID: 34788012},
}

@article{Klove2023,
	title        = {{A~Machine-Learning-Based Approach for Solving Atomic Structures of Nanomaterials Combining Pair Distribution Functions with Density Functional Theory}},
	author       = {Kløve, Magnus and Sommer, Sanna and Iversen, Bo B. and Hammer, Bjørk and Dononelli, Wilke},
	year         = 2023,
	journal      = {Adv. Mater.},
	volume       = 35,
	number       = 13,
	pages        = 2208220,
	doi          = {https://doi.org/10.1002/adma.202208220},
}

@article{Anker2022,
	title        = {{Extracting structural motifs from pair distribution function data of nanostructures using explainable machine learning}},
	author       = {Anker, Andy S. and Kj{\ae}r, Emil T. S. and Juelsholt, Mikkel and Christiansen, Troels Lindahl and Skj{\ae}rv{\o}, Susanne Linn and J{\o}rgensen, Mads Ry Vogel and Kantor, Innokenty and S{\o}rensen, Daniel Risskov and Billinge, Simon J. L. and Selvan, Raghavendra and Jensen, Kirsten M. {\O}.},
	year         = 2022,
	month        = {Oct},
	day          = {01},
	journal      = {npj Comput. Mater.},
	volume       = 8,
	number       = 1,
	pages        = 213,
	doi          = {10.1038/s41524-022-00896-3},
	issn         = {2057-3960},
}

@incollection{Egami2003b,
	title        = {{Chapter 3 - The Method of Total Scattering and Atomic Pair Distribution Function Analysis}},
	author       = {Egami Takeshi and Simon J.L. Billinge},
	year         = 2012,
	booktitle    = {Underneath the Bragg Peaks},
	publisher    = {Pergamon},
	series       = {Pergamon Materials Series},
	volume       = 16,
	pages        = {55–111},
	doi          = {https://doi.org/10.1016/B978-0-08-097133-9.00003-4},
	issn         = {1470-1804},
	url          = {https://www.sciencedirect.com/science/article/pii/B9780080971339000034},
	editor       = {Takeshi Egami and Simon J.L. Billinge}
}

@book{Egami2003a,
	title        = {{Underneath the Bragg Peaks: Structural Analysis of Complex Materials}},
	author       = {Egami, T. and Billinge, S.J.L.},
	year         = 2003,
	publisher    = {Pergamon},
	series       = {Pergamon Materials Series},
	isbn         = 9780080543383,
	url          = {https://books.google.co.jp/books?id=lHxXgfHP3igC}
}

@article{Gallington2023,
	title        = {{Review of Current Software for Analyzing Total X-ray Scattering Data from Liquids}},
	author       = {Gallington, Leighanne C. and Wilke, Stephen K. and Kohara, Shinji and Benmore, Chris J.},
	year         = 2023,
	journal      = {Quantum Beam Sci.},
	volume       = 7,
	number       = 2,
	doi          = {10.3390/qubs7020020},
	issn         = {2412-382X},
	url          = {https://www.mdpi.com/2412-382X/7/2/20},
	article-number = 20
}

@inbook{Petkov2012,
	title        = {{Pair Distribution Functions Analysis}},
	author       = {Petkov, Valeri},
	year         = 2012,
	booktitle    = {Characterization of Materials},
	publisher    = {John Wiley \& Sons, Ltd},
	pages        = {1–14},
	doi          = {https://doi.org/10.1002/0471266965.com159},
	isbn         = 9780471266969,
}

@article{McGreevy1988,
	title        = {{Reverse Monte Carlo Simulation: A New Technique for the Determination of Disordered Structures}},
	author       = {R. L. McGreevy and L. Pusztai},
	year         = 1988,
	journal      = {Mol. Simul.},
	publisher    = {Taylor & Francis},
	volume       = 1,
	number       = 6,
	pages        = {359–367},
	doi          = {10.1080/08927028808080958},
}

@article{Juhas2006,
	title        = {{Ab initio determination of solid-state nanostructure}},
	author       = {Juh{\'a}s, P. and Cherba, D. M. and Duxbury, P. M. and Punch, W. F. and Billinge, S. J. L.},
	year         = 2006,
	month        = {Mar},
	day          = {01},
	journal      = {Nature},
	volume       = 440,
	number       = 7084,
	pages        = {655–658},
	doi          = {10.1038/nature04556},
	issn         = {1476-4687},
}

@article{Petkov2002,
	title        = {{Structure of Intercalated Cs in Zeolite ITQ-4: An Array of Metal Ions and Correlated Electrons Confined in a Pseudo-1D Nanoporous Host}},
	author       = {Petkov, V. and Billinge, S. J. L. and Vogt, T. and Ichimura, A. S. and Dye, J. L.},
	year         = 2002,
	month        = {Jul},
	journal      = {Phys. Rev. Lett.},
	publisher    = {American Physical Society},
	volume       = 89,
	pages        = {075502},
	doi          = {10.1103/PhysRevLett.89.075502},
	issue        = 7,
	numpages     = 4
}

@article{Farrow2007,
	title        = {{PDFfit2 and PDFgui: computer programs for studying nanostructure in crystals}},
	author       = {Farrow, C L and Juhas, P and Liu, J W and Bryndin, D and Božin, E S and Bloch, J and Proffen, Th and Billinge, S J L},
	year         = 2007,
	month        = {jul},
	journal      = {J. Phys.: Condens. Matter},
	volume       = 19,
	number       = 33,
	pages        = 335219,
	doi          = {10.1088/0953-8984/19/33/335219},
}

@article{Proffen1999,
	title        = {{{\it PDFFIT}, a program for full profile structural refinement of the atomic pair distribution function}},
	author       = {Proffen, Th. and Billinge, S. J. L.},
	year         = 1999,
	month        = {Jun},
	journal      = {J. Appl. Crystallogr.},
	volume       = 32,
	number       = 3,
	pages        = {572–575},
	doi          = {10.1107/S0021889899003532},
}

@article{Juhas2015,
	title        = {{Complex modeling: a strategy and software program for combining multiple information sources to solve ill posed structure and nanostructure inverse problems}},
	author       = {Juh{á}s, Pavol and Farrow, Christopher~L. and Yang, Xiaohao and Knox, Kevin~R. and Billinge, Simon~J.~L.},
	year         = 2015,
	month        = {Nov},
	journal      = {Acta Crystallogr. A},
	volume       = 71,
	number       = 6,
	pages        = {562–568},
	doi          = {10.1107/S2053273315014473},
}

@article{Skinner2012,
	title        = {{Area detector corrections for high quality synchrotron X-ray structure factor measurements}},
	author       = {Lawrie B. Skinner and Chris J. Benmore and John B. Parise},
	year         = 2012,
	journal      = {Nucl. Instrum. Methods Phys. Res. A},
	volume       = 662,
	number       = 1,
	pages        = {61–70},
	doi          = {https://doi.org/10.1016/j.nima.2011.09.031},
	issn         = {0168-9002},
	url          = {https://www.sciencedirect.com/science/article/pii/S0168900211017864}
}

@article{Cromer1970,
	title        = {{Relativistic Calculation of Anomalous Scattering Factors for X Rays}},
	author       = {Cromer, Don T. and Liberman, David},
	year         = 1970,
	month        = {09},
	journal      = {J. Chem. Phys.},
	volume       = 53,
	number       = 5,
	pages        = {1891–1898},
	doi          = {10.1063/1.1674266},
	issn         = {0021-9606},
}

@article{Waasmaier1995,
	title        = {{New analytical scattering-factor functions for free atoms and ions}},
	author       = {Waasmaier, D. and Kirfel, A.},
	year         = 1995,
	month        = {May},
	journal      = {Acta Crystallogr. A},
	volume       = 51,
	number       = 3,
	pages        = {416–431},
	doi          = {10.1107/S0108767394013292},
}

@article{Balyuzi1975,
	title        = {{Analytic approximation to incoherently scattered X-ray intensities}},
	author       = {Balyuzi, H. H. M.},
	year         = 1975,
	month        = {Sep},
	journal      = {Acta Crystallogr. A},
	volume       = 31,
	number       = 5,
	pages        = {600–602},
	doi          = {10.1107/S0567739475001295},
}

@article{Debye1915,
	title        = {{Zerstreuung von {R}{\"o}ntgenstrahlen}},
	author       = {Debye, Peter},
	year         = 1915,
	journal      = {Ann. Phys. (Berlin)},
	publisher    = {Wiley Online Library},
	volume       = 351,
	number       = 6,
	pages        = {809–823},
	doi          = {10.1002/andp.19153510606}
}

@article{Norman1957,
	title        = {{The Fourier transform method for normalizing intensities}},
	author       = {Norman, N.},
	year         = 1957,
	month        = {May},
	journal      = {Acta Crystallogr.},
	volume       = 10,
	number       = 5,
	pages        = {370–373},
	doi          = {10.1107/S0365110X57001085},
}

@article{Krogh-Moe1956,
	title        = {{A method for converting experimental X-ray intensities to an absolute scale}},
	author       = {Krogh-Moe, J.},
	year         = 1956,
	month        = {Nov},
	journal      = {Acta Crystallogr.},
	volume       = 9,
	number       = 11,
	pages        = {951–953},
	doi          = {10.1107/S0365110X56002655},
}

@article{Thijsse1984,
	title        = {{The accuracy of experimental radial distribution functions for metallic glasses}},
	author       = {Thijsse, B. J.},
	year         = 1984,
	month        = {Apr},
	journal      = {J. Appl. Crystallogr.},
	volume       = 17,
	number       = 2,
	pages        = {61–76},
	doi          = {10.1107/S002188988401102X},
}

@article{Paalman1962,
	title        = {{Numerical Evaluation of X-Ray Absorption Factors for Cylindrical Samples and Annular Sample Cells}},
	author       = {Paalman, H. H. and Pings, C. J.},
	year         = 1962,
	month        = {08},
	journal      = {J. Appl. Phys.},
	volume       = 33,
	number       = 8,
	pages        = {2635–2639},
	doi          = {10.1063/1.1729034},
	issn         = {0021-8979},
}

@article{Soper2011,
	title        = {{Extracting the pair distribution function from white-beam X-ray total scattering data}},
	author       = {Soper, Alan K. and Barney, Emma R.},
	year         = 2011,
	month        = {Aug},
	journal      = {J. Appl. Crystallogr.},
	volume       = 44,
	number       = 4,
	pages        = {714–726},
	doi          = {10.1107/S0021889811021455},
}

@article{Xiangyun2004,
	title        = {{{\it PDFgetX2}: a GUI-driven program to obtain the pair distribution function from X-ray powder diffraction data}},
	author       = {Qiu, Xiangyun and Thompson, Jeroen W. and Billinge, Simon J. L.},
	year         = 2004,
	month        = {Aug},
	journal      = {J. Appl. Crystallogr.},
	volume       = 37,
	number       = 4,
	pages        = 678,
	doi          = {10.1107/S0021889804011744},
}

@article{Juhas2013,
	title        = {{{\it PDFgetX3}: a rapid and highly automatable program for processing powder diffraction data into total scattering pair distribution functions}},
	author       = {Juh{á}s, P. and Davis, T. and Farrow, C.~L. and Billinge, S.~J.~L.},
	year         = 2013,
	month        = {Apr},
	journal      = {J. Appl. Crystallogr.},
	volume       = 46,
	number       = 2,
	pages        = {560–566},
	doi          = {10.1107/S0021889813005190},
}

@article{Warren1970,
	title        = {{Corrections for intensity measurements from glass samples}},
	author       = {Warren, B. E. and Mozzi, R. L.},
	year         = 1970,
	month        = {Mar},
	journal      = {J. Appl. Crystallogr.},
	volume       = 3,
	number       = 2,
	pages        = {59–65},
	doi          = {10.1107/S0021889870005654},
}

@article{WAGNER1978,
	title        = {{Direct methods for the determination of atomic-scale structure of amorphous solids (X-ray, electron, and neutron scattering)}},
	author       = {C.N.J Wagner},
	year         = 1978,
	journal      = {J. Non-Cryst. Solids},
	volume       = 31,
	number       = 1,
	pages        = {1–40},
	doi          = {https://doi.org/10.1016/0022-3093(78)90097-2},
	issn         = {0022-3093},
	url          = {https://www.sciencedirect.com/science/article/pii/0022309378900972},
	note         = {Proceedings of the Topical Conference on Atomic Scale Structure of Amorphous Solids}
}

@article{Petkov1993,
	title        = {{{\it PEDX}: a program for radial-distribution-function analysis of energy-dispersive X-ray diffraction data from disordered systems}},
	author       = {Petkov, V. and Waseda, Y.},
	year         = 1993,
	month        = {Apr},
	journal      = {J. Appl. Crystallogr.},
	volume       = 26,
	number       = 2,
	pages        = {295–302},
	doi          = {10.1107/S0021889892010495},
}

@article{Petkov1989,
	title        = {{{\it RAD}, a program for analysis of X-ray diffraction data from amorphous materials for personal computers}},
	author       = {Petkov, V.},
	year         = 1989,
	month        = {Aug},
	journal      = {J. Appl. Crystallogr.},
	volume       = 22,
	number       = 4,
	pages        = {387–389},
	doi          = {10.1107/S0021889889002104},
}

@article{Raimondi2023,
	title        = {{The Extremely Brilliant Source storage ring of the European Synchrotron Radiation Facility}},
	author       = {Raimondi, Pantaleo and Benabderrahmane, Chamseddine and Berkvens, Paul and Biasci, Jean Claude and Borowiec, Pawel and Bouteille, Jean-Francois and Brochard, Thierry and Brookes, Nicholas B. and Carmignani, Nicola and Carver, Lee R. and Chaize, Jean-Michel and Chavanne, Joel and Checchia, Stefano and Chushkin, Yuriy and Cianciosi, Filippo and Di Michiel, Marco and Dimper, Rudolf and D'Elia, Alessandro and Einfeld, Dieter and Ewald, Friederike and Farvacque, Laurent and Goirand, Loys and Hardy, Laurent and Jacob, Jorn and Jolly, Laurent and Krisch, Michael and Le Bec, Gael and Leconte, Isabelle and Liuzzo, Simone M. and Maccarrone, Cristian and Marchial, Thierry and Martin, David and Mezouar, Mohamed and Nevo, Christian and Perron, Thomas and Plouviez, Eric and Reichert, Harald and Renaud, Pascal and Revol, Jean-Luc and Roche, Beno{\^i}t and Scheidt, Kees-Bertus and Serriere, Vincent and Sette, Francesco and Susini, Jean and Torino, Laura and Versteegen, Reine and White, Simon and Zontone, Federico},
	year         = 2023,
	month        = {Apr},
	day          = 24,
	journal      = {Commun. Phys.},
	volume       = 6,
	number       = 1,
	pages        = 82,
	doi          = {10.1038/s42005-023-01195-z},
	issn         = {2399-3650},
}

@article{Peterson2021,
	title        = {{Illustrated formalisms for total scattering data: a guide for new practitioners}},
	author       = {Peterson, Peter F. and Olds, Daniel and McDonnell, Marshall T. and Page, Katharine},
	year         = 2021,
	month        = {Feb},
	journal      = {J. Appl. Crystallogr.},
	volume       = 54,
	number       = 1,
	pages        = {317–332},
	doi          = {10.1107/S1600576720015630},
}

@misc{PDFRABBIT,
	author       = {Hossain, Rana},
	title        = {{PDF-RABBIT}: software for X-ray total scattering analysis},
	year         = 2026,
	howpublished = {\url{https://github.com/Rana-Phy/PDF-RABBIT}},
	note         = {Accessed: 2026-12-03},
}

\bibliographystyle{apsrev4-2}

\end{document}